# Flow boiling heat transfer of refrigerant R32 in enhanced tubes with microscale structures

Junjie Wu [a], Wei Li [a,b,*], Xiang-Feng Kong [c,d], Jiang Jun [c,d]

[a] Department of Mechanical and Electrical Engineering, Qingdao University of Science and Technology, Qingdao 266061, China

[b] Department of Energy Engineering, Zhejiang University, Hangzhou 310027, China

[c] Qingdao Haier Air Conditioner Co., Ltd., Qingdao 266000, China

[d] Hefei Haier Air Conditioner Co., Ltd., No. 200, Fanhua Avenue, Economic Development Zone, Hefei 230601, Anhui, China

*Address correspondence to Wei Li, Professor and ASME Fellow in Department of Energy Engineering, Zhejiang University, Hangzhou 310027, China.

E-mail address: weili96@zju.edu.cn. Phone number: 0571-87952244, Fax number: 0571-87952244

**Abstract:**

Copper micro-fin tubes are extensively utilized in all kinds of heat transfer equipment for their excellent two-phase heat transfer performance. However, copper is a relatively expensive material. In this study, it is hoped that by treating the stainless steel tubes, their boiling heat transfer performance will approach or even exceed that of copper micro-fin tubes and thus achieve the purpose of replacing copper micro-fin tubes. This study examined the flow boiling performance of three stainless steel enhanced tubes (SS-E1, SS-E2 and SS-E3 tubes with reticulate pattern, reticulate/laser texturing and reticulate/sandblasted structures) and one copper micro-fin tube (Cu-MF) was investigated using refrigerant R32. The effects of various factors on boiling heat transfer were explored, including mass fluxes (100~310 $kg/m^2s$), saturation temperatures (279 K and 283 K), and average vapor quality (0.2~0.8). The results showed that the heat transfer coefficients (HTCs) were positively correlated with mass flux, vapor quality and saturation temperature. The HTCs of SS-E2 tube were slightly lower than those of Cu-MF tube, and the HTCs of SS-E3 tubes were notably higher compared to the Cu-MF tubes under high flux conditions. Both laser texturing and sandblasting treatments improve boiling heat transfer performance. The original correlation was corrected to obtain the correlation of the boiling HTC applicable to the four enhanced tubes.

# Introduction

In contemporary engineering applications, achieving efficient heat transfer remains crucial across various sectors such as refrigeration, chemical processing, and energy. Improving the performance of heat transfer tubes is paramount in optimizing thermal management processes. Researchers have increasingly focused on methods to augment heat transfer capabilities through advanced surface treatments and modifications. These efforts are pivotal for meeting the escalating demand for improved energy efficiency and sustainability in industrial processes.

In recent years, numerous scholars have extensively extensive research on tubes with threaded, finned, and grooved structures [1][2][3] within the realm of two-phase heat transfer to enhance heat transfer efficiency. Recently, a new type of three-dimensional enhanced tube, characterized by an alternating arrangement of dimples and protrusions[4][5][6], has also attracted significant attention from the academic community. Zheng et al. [7] discovered that micro-fin tubes enhance nucleate boiling by increasing the nucleation sites. The micro-fins induce helical flow in the refrigerant, which helps maintain wall wetting over a wider range of vapor qualities. While changes in mass flux have minimal impact on heat transfer at the bottom surface, they significantly influence heat transfer at the top surface. Li et al. [8] conducted pool boiling experiments on the outer surface of a tube with T-shaped fins. They found that increasing the fin density enhances the number of bubble nucleation sites, resulting in larger and faster bubbles upon departure. They also determined the fin density that maximizes the HTC. Sun et al. [9] investigated the heat transfer characteristics of flow on the annular side of herringbone micro-fin tubes and 1EHT tubes. They found that the HTCs for both types of enhanced tubes were significantly higher than those of smooth tubes. Moreover, the HTC on the annular side was notably higher than on the inner side of the tubes. When the annular spacing on the outer side of the tubes decreased, there was a tendency for heat transfer deterioration to occur. Li et al. [10][11] studied the flow patterns of refrigerants in two-phase flow within EHT tubes made of copper and stainless steel. Their results indicated that HTCs are observed in annular flow. Compared to smooth tubes, EHT tubes can transition to annular flow at lower vapor quality conditions. They also proposed a potential fluctuation equation based on continuity relations. Many researchers have also found that the surface structure can facilitate the transition of flow patterns and the formation of annular flow during two-phase flow processes[12][13].

In addition to the aforementioned larger surface structures, such as herringbone patterns, internal threads, and pits, surface modification treatments that create micro- and nanoscale surface structures on heat transfer surfaces can also significantly influence two-phase heat transfer. Examples of such treatments include sandblasting [14][15], sintering [16][17], etching [18][19], hydrophobic/hydrophilic surface treatments [20][21], and laser processing [22] et al. Hasan-Ganjeh et al. [23] treated the smooth copper tube surface using two methods: sandblasting and chemical etching (soaking in acetic acid), resulting in a micro-nano scale surface. The results indicate that this treatment slightly improves the surface's wettability, and the boiling HTCs increased by 256%. Wang et al. [24] applied a porous coating with numerous cavities on the surface of a smooth tube by sintering metal powder particles. The study found that these coatings reduce the superheat required for boiling heat transfer, promoting bubble nucleation during the boiling process, thus enhancing boiling heat transfer. Additionally, the effects of different particle diameters and coating thicknesses on boiling heat transfer were analyzed. Cao et al. [25] examined the boiling heat transfer performance of stainless steel tubes with sintered and electroplated composite coatings. Compared to the bare tubes, the coated tube facilitate the transition of the refrigerant to annular flow under lower vapor quality conditions. The coatings enhance the wettability of the surface, resulting in thinner liquid film thickness downward and larger primary bubbles upward. Consequently, the HTCs are significantly higher than the bare tubes. Mousa et al. [26] developed CuO microstructures on the copper smooth tubes and internally finned tubes by immersing them in an alkaline solution, and investigated their boiling heat transfer performance. The results showed a significant increase in both the HTC and pressure drop in the smooth tubes with the added microstructures, primarily due to the increased nucleation sites for bubbles. However, the addition of microstructures to the finned tubes led to a decrease in both HTC and pressure drop to varying extents. Chen et al. [27] and Wan et al. [28] developed and manufactured stepped lattice finned tubes with mixed hydrophilic and hydrophobic surfaces and examined their performance in two-phase heat transfer. Their findings indicated that, during boiling, the internal hydrophobic surface lowers the barrier for bubble nucleation, while the external hydrophilic surface prevents the heat transfer surface from being obstructed by a vapor film. Conversely, in condensation heat transfer, the external hydrophilic surface decreases the barrier for droplet nucleation, while the internal hydrophobic surface enhances dropwise condensation.

The micro-fin tubes feature internal threaded grooves, which significantly enhance heat transfer efficiency while having a relatively minor impact on pressure drop [29]. These characteristics have made them widely used in industry. Copper, known for its high thermal conductivity, is one of the most commonly used materials for micro-fin tubes. Although copper offers excellent thermal conductivity, it is relatively expensive. In contrast, stainless steel, which is more cost-effective and exhibits good corrosion resistance, has a lower thermal conductivity. This study aims to enhance the boiling heat transfer performance of stainless steel heat transfer tubes so that it approaches or even surpasses that of copper micro-fin tubes, thereby enabling the replacement of copper micro-fin tubes with stainless steel alternatives.

To achieve this goal, our research team has developed and produced a series of new stainless steel tubes with reticulate pattern internal surfaces. These surfaces were further treated using laser texturing and sandblasting to create micro- and nanoscale structures. The heat transfer characteristics of refrigerant R32 in these novel enhanced tubes were examined through experimental studies. Factors such as mass flux, vapor quality, and saturation temperature were explored for their effects on boiling heat transfer, and comparisons were made with commercially available copper micro-fin tubes. Based on the experimental results, a modified correlation for the flow boiling HTC was developed, suitable for the enhanced tubes studied. This research offers valuable insights for the future advancement and utilization of novel heat transfer tubes.

# 1 Experimental Detail

## 1.1 Experimental setup and data reduction

The test section is the core testing component of the experimental setup, as shown in Fig. 1. This section consists of a shell-and-tube counterflow heat exchanger, where the refrigerant flows inside the tubes and deionized water flow on the annular side. The effective heat transfer length is 2 meters, and the inner diameter of the outer tube is 14 mm. Detailed descriptions of the experimental setup, including data processing for vapor quality, HTC and frictional pressure drop, and specifics of the uncertainty analysis, are provided in several previously published papers by our research group [30][31][32]. Table 1 shows the uncertainties of the main parameters, with the maximum uncertainty in the HTC being 10.47%, indicating that the experimental setup has high precision.

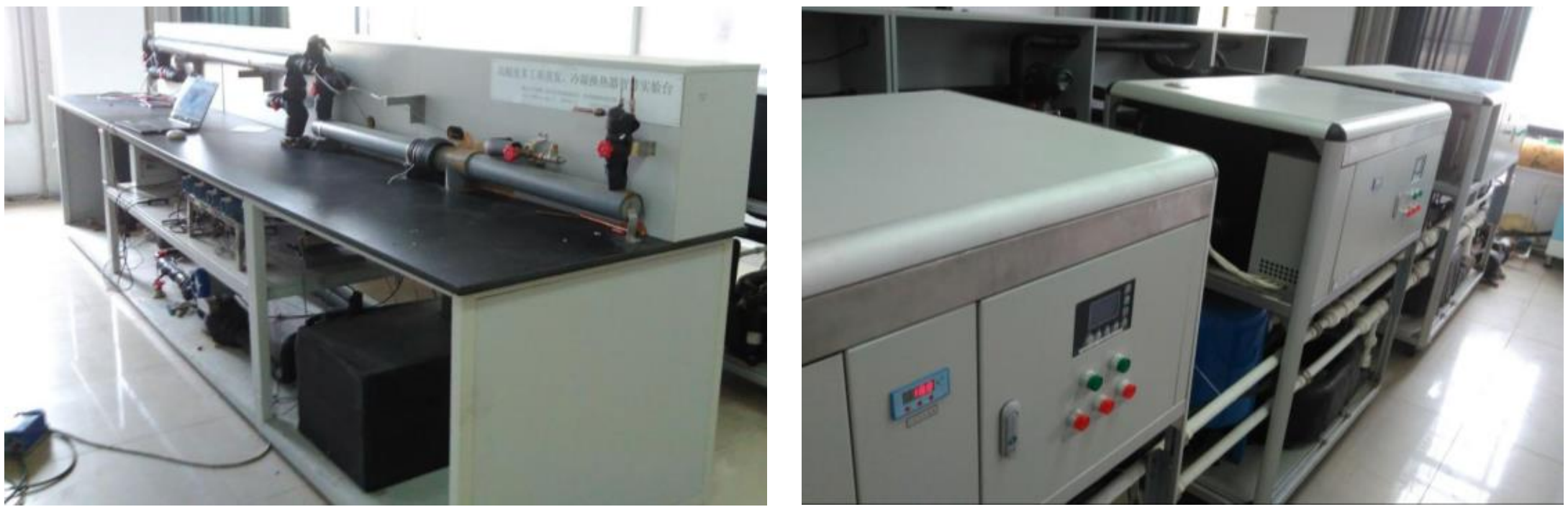

(a) (b)

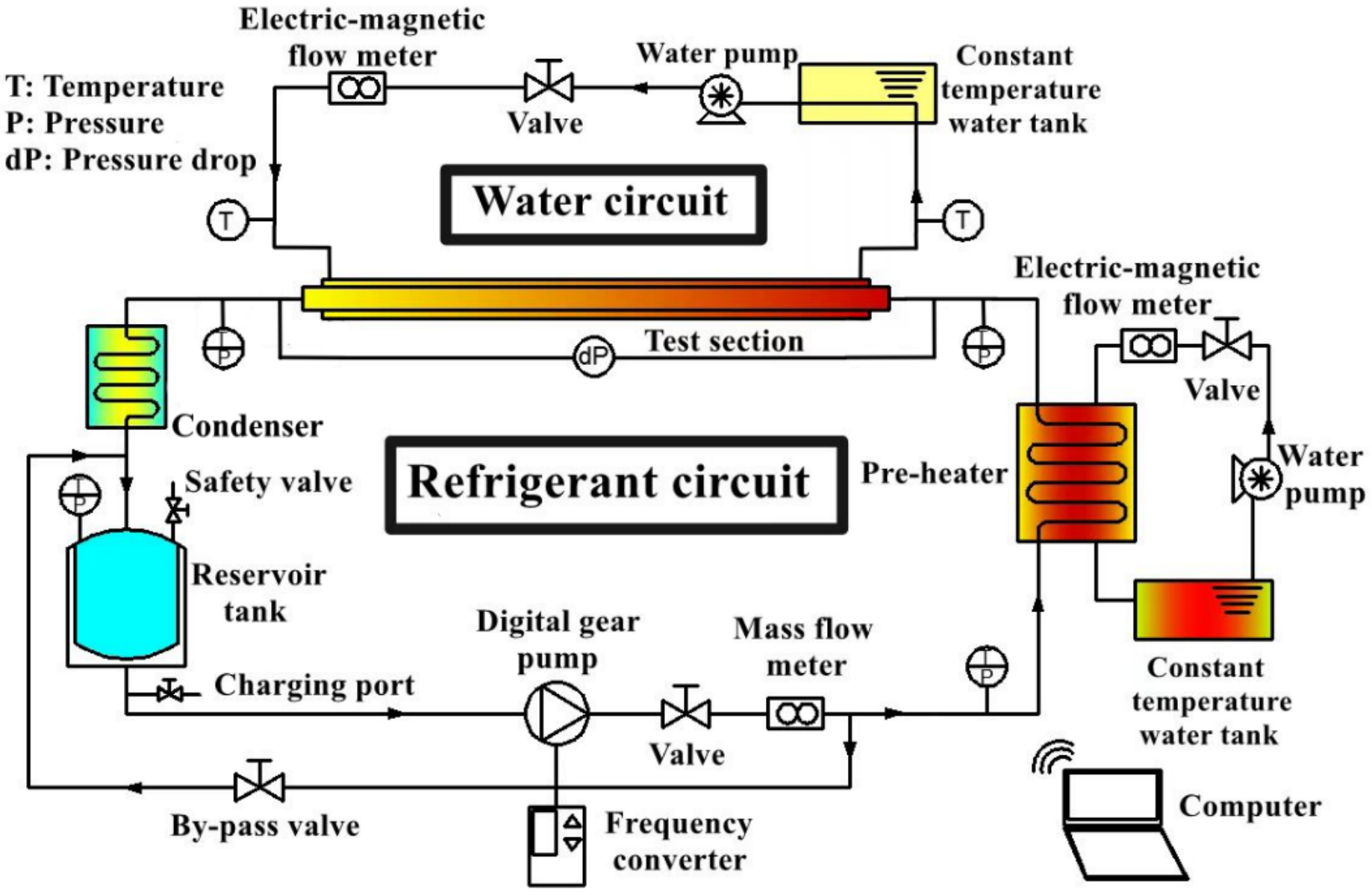

(c)

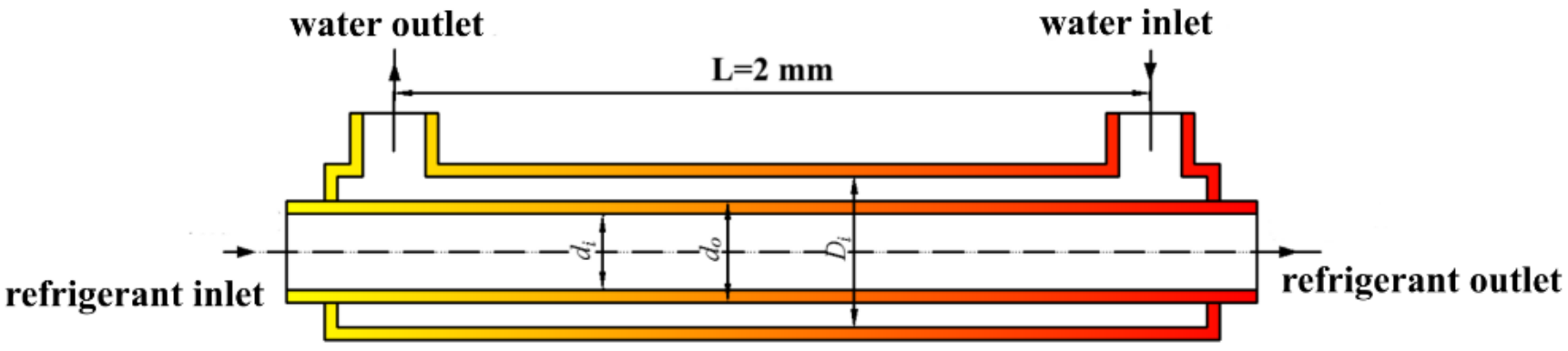

(d)

Fig. 1. The front (a) and back (b) views of the experimental bench; Schematic diagram of the experimental setup: (c) system flowchart; (d) diagram of the test section

Table 1 Uncertainties in some critical parameters

| Parameters | Maximum uncertainty |
| --- | --- |
| Diameter | ±0.02 mm |
| Length | ±1 mm |
| Temperature, $T$ | ± 0.05 K |
| Pressure, $P$ | ± 0.2% of full scale |
| Mass flow rate, $m$ | ± 0.2% of reading |
| Mass flux, $G_{ref}$ | ±2.17% |
| Heat flux, $q$ | ±3.21% |
| vapor quality, $x$ | ±3.69% |
| HTC, $h$ | ±10.47% |
| friction pressure drop, $\Delta P_f$ | ±3.93% |

## 1.2 Tested tube

There are six test tubes in this study, including three stainless steel enhanced tubes are reticulate-1 tube, reticulate-1/laser texturing tube and reticulate-2/sandblasted tube, which are named as SS-E1, SS-E2 and SS-E3 tubes, respectively. One stainless steel smooth tube (SS-ST tube), one copper micro-fin tube (Cu-MF tube) and one copper smooth tube (Cu-ST tube). All test tubes had an outer diameter of 9.52 mm and a wall thickness of 0.6 mm, with surface structures on the inside of the tube. Table 2 provides the statistical data on the surface structure parameters for the six tubes.

Fig. 2(a), (b) and (c) show the physical, three-dimensional and profile figures of the reticulate-1 tube (SS-E1 tube), respectively. The inner wall of the tube is covered with a reticulate texture structure which in turn forms a number of rhombic raised structures, the height of the rhombic raised structures is 0.2 mm, the width of the top is 0.4 mm, and the width of the bottom is 0.7 mm; the distance between neighboring raised structures is 0.1 mm, and the helix angles of the grooves are +30° and -30°.

The reticulate-1/laser texturing tube (SS-E2 tube) is obtained laser texturing treatment the surface of the reticulate-1 tube (SS-E1 tube). Laser texturing is a surface treatment technology, is the use of high energy, high repetition frequency pulsed laser beam in the focus of the negative off-focus irradiation to the tube surface to implement the preheating and strengthening, in the focus after the focusing point of incidence to the surface of the tube to form a number of tiny melting pool. Fig. 2 (d) and (e) show details of the bottom of the reticulate fins of the SS-E1 and SS-E2 tubes, respectively. Fig. 2 (f) and (g) show detailed views of the top of the tabs of the SS-E1 and SS-E2 tubes, respectively (photographed under a 1000x electron microscope).

Fig. 2(h), (i) and (j) show the physical, three-dimensional structural and contour views of the reticulate-2/sandblasted tube (SS-E3), respectively. The reticulate pattern structure of the SS-E3 tube has smaller dimensions compared to the SS-E1 and SS-E2 tubes, with a fin height of 0.1 mm, a top width of 0.2 mm, a bottom width of 0.28 mm, a distance of 0.05 mm between neighboring tab structures, and helix angles of the grooves are +15° and -15°. And the inner surface was sandblasted. Sandblasting [14], a surface treatment technique, involves the bombardment of the tube's surface with alumina particles, leading to the creation of irregular micro-pits. These pits have diameters ranging from 5 to 10 μm and depths of about 1 μm. Fig. 2(k) and (l) present detailed images of the SS-E3 tube surface, captured using electron microscopy at 100x and 1000x magnifications, respectively.

To evaluate the performance of these stainless steel tubes, a copper micro-fin tube (Cu-MF tube) was included as a reference standard in this study. Fig. 2 (m), (n) and (o) show the physical, three-dimensional structural and contour views of the Cu-MF tube, respectively. The fin height is about 0.12 mm, fin top width is about 0.17 mm, fin bottom width is about 0.22 mm, and fin pitch is about 0.2 mm. helix angle is 15°.

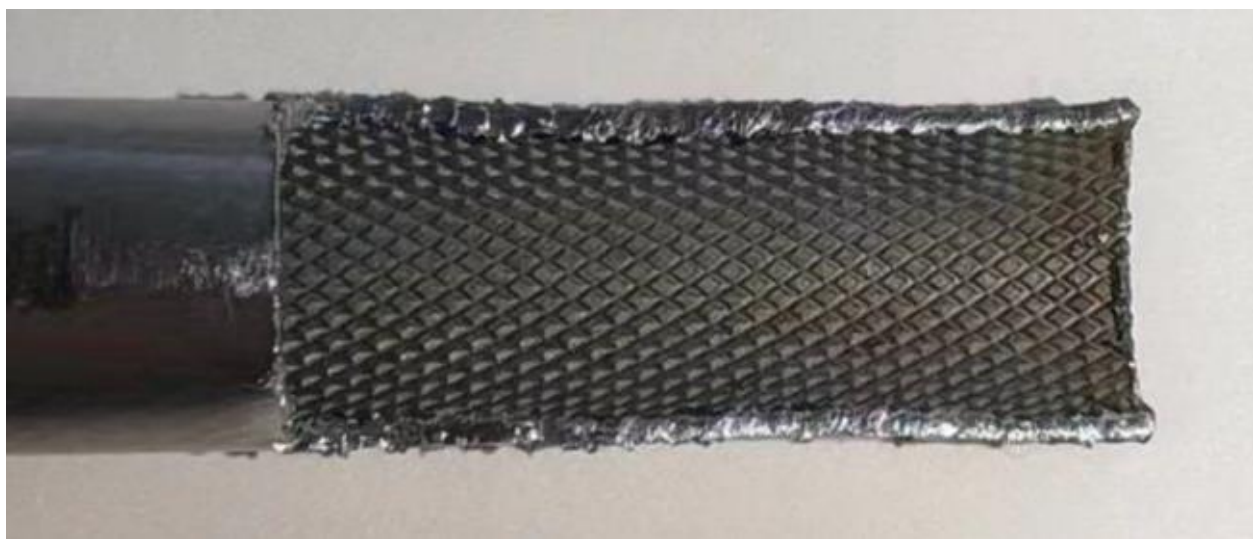

(a)

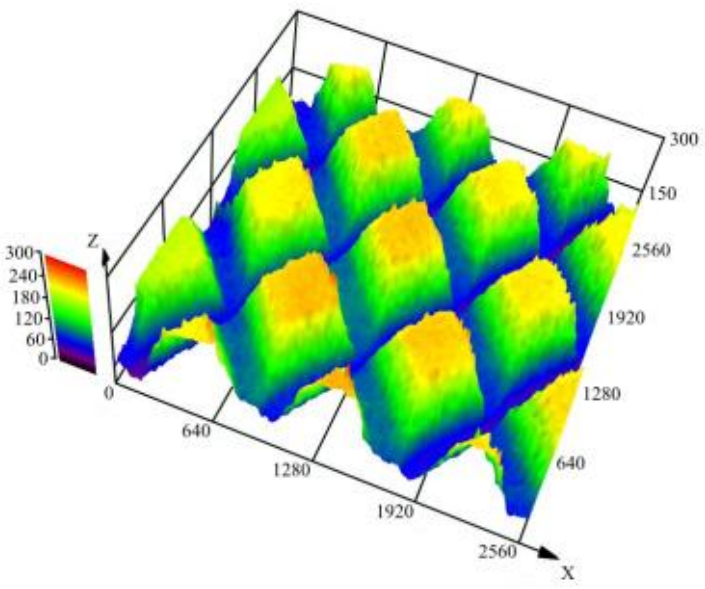

(b)

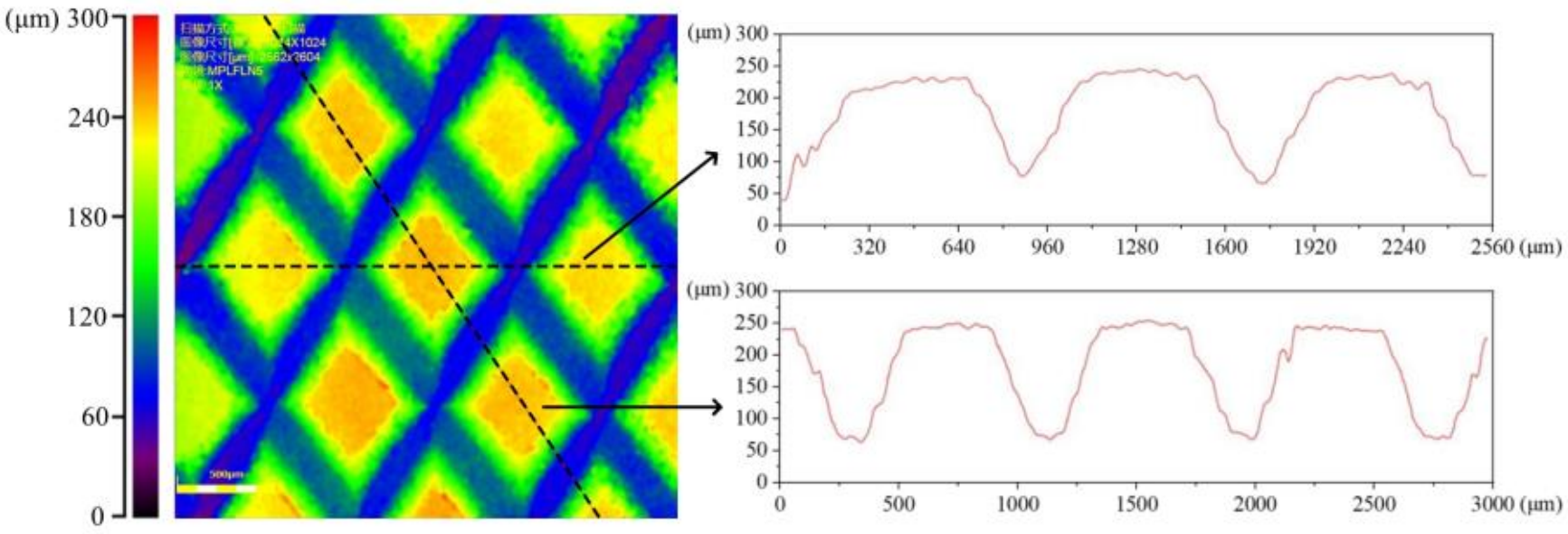

(c)

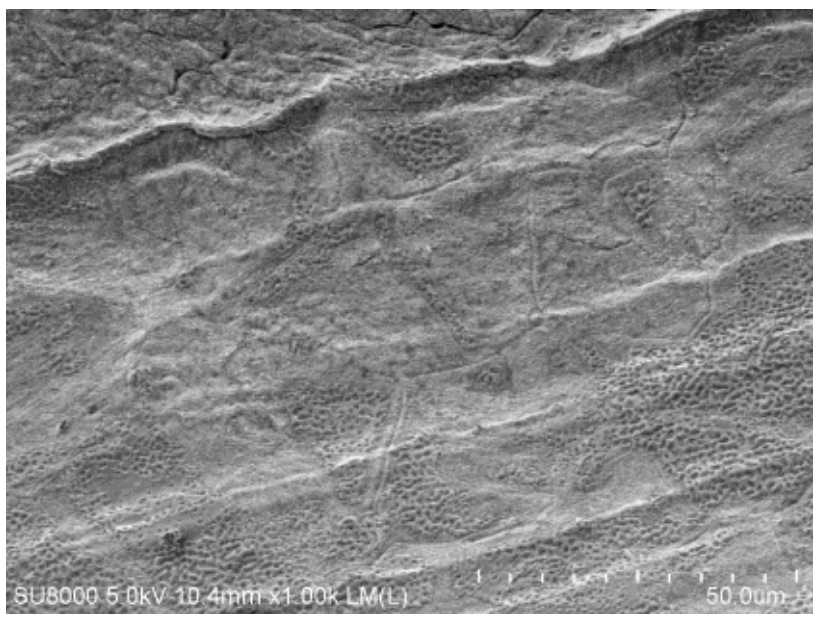

(d)

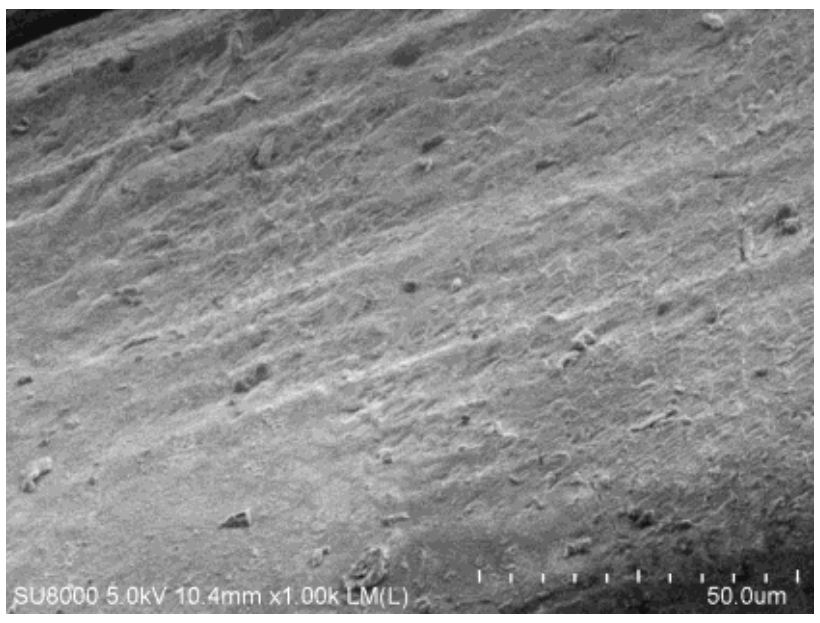

(e)

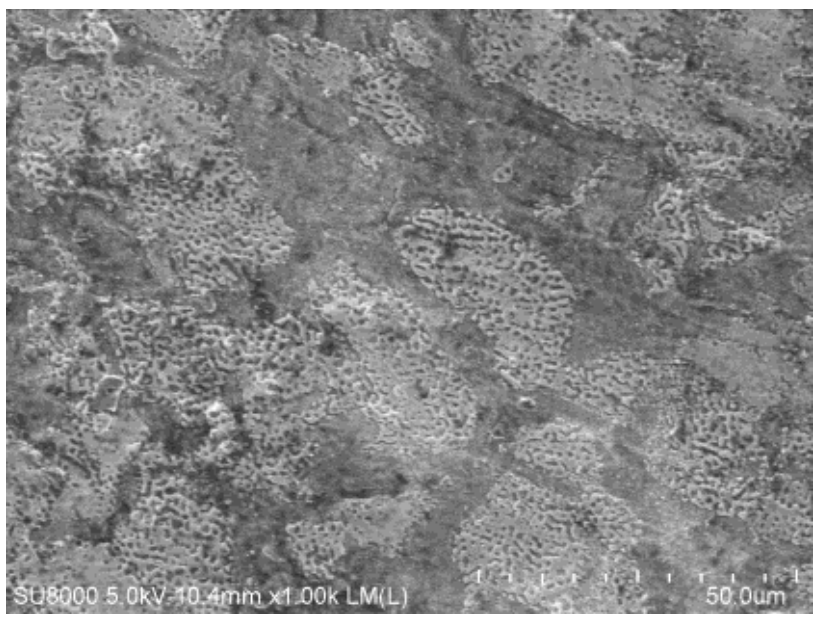

(f)

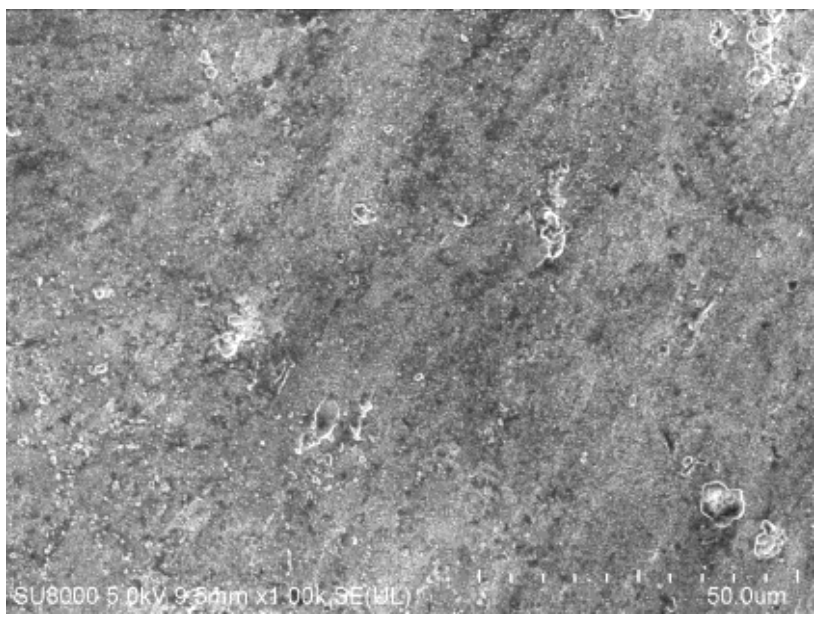

(g)

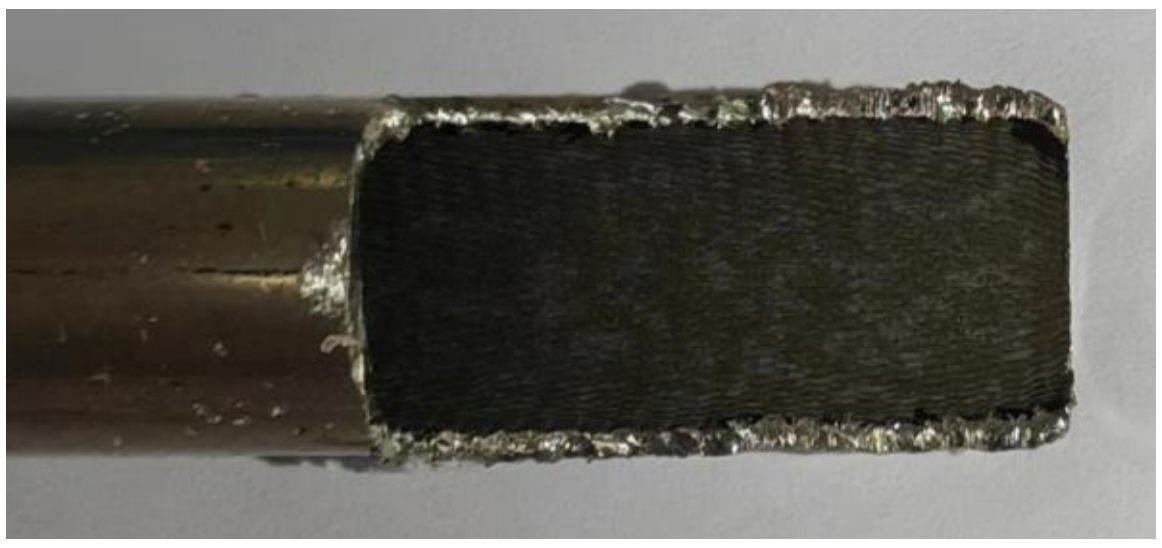

(h)

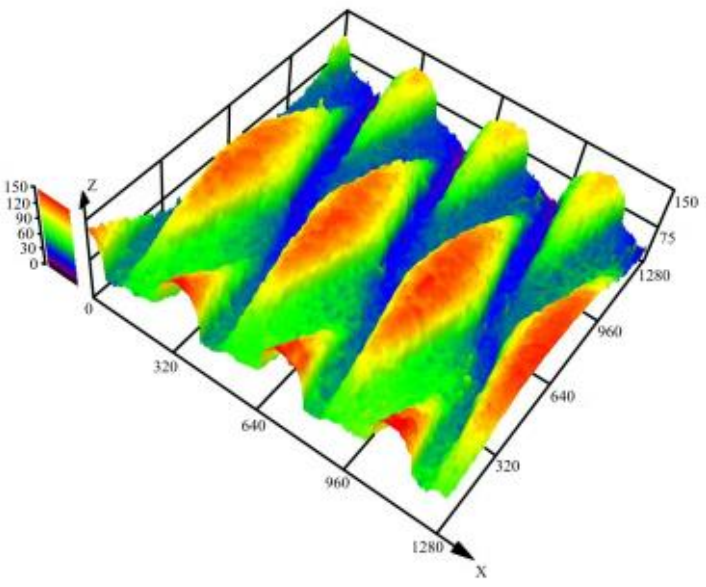

150
120
90
60
30
0
Z
0
320
640
960
1280
X
320
640
960
1280
75
150

(i)

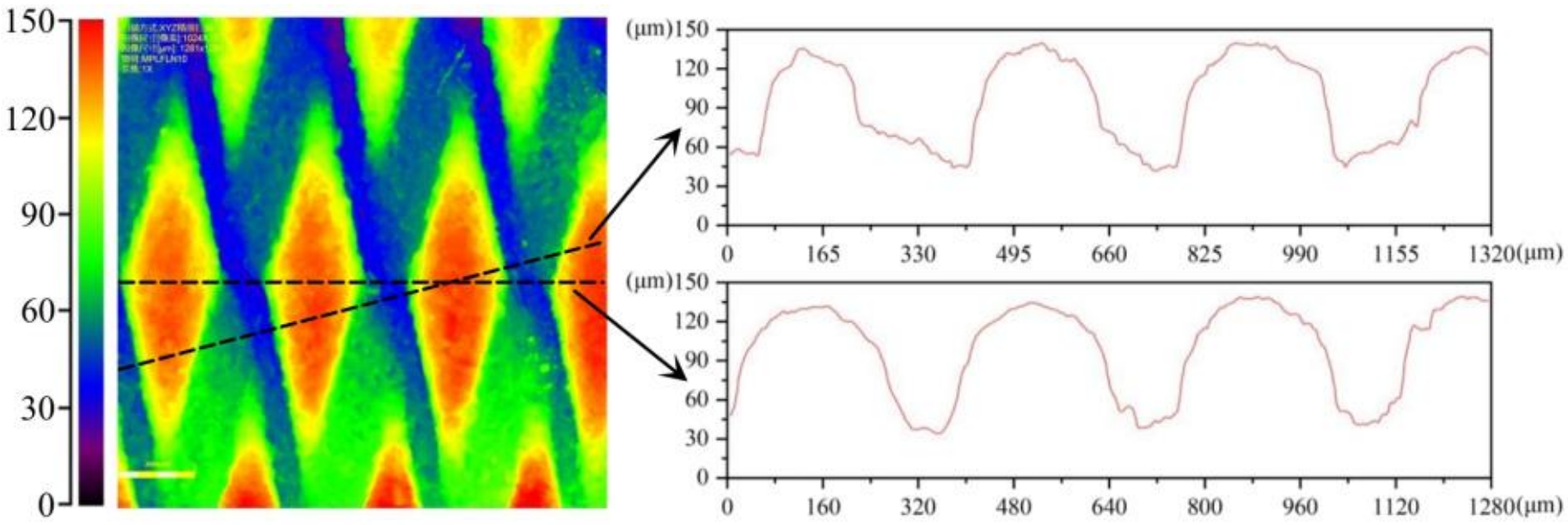

150
120
90
60
30
0
MPLFLN10
(μm)
150 120 90 60 30 0
0 165 330 495 660 825 990 1155 1320(μm)
(μm)
150 120 90 60 30 0
0 160 320 480 640 800 960 1120 1280(μm)

(j)

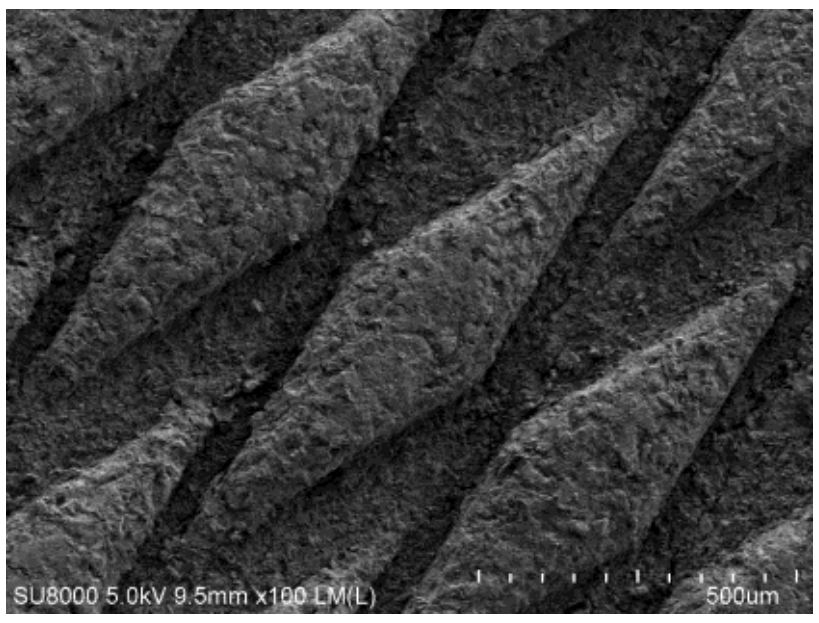

SU8000 5.0kV 9.5mm x100 LM(L)
500um

(k)

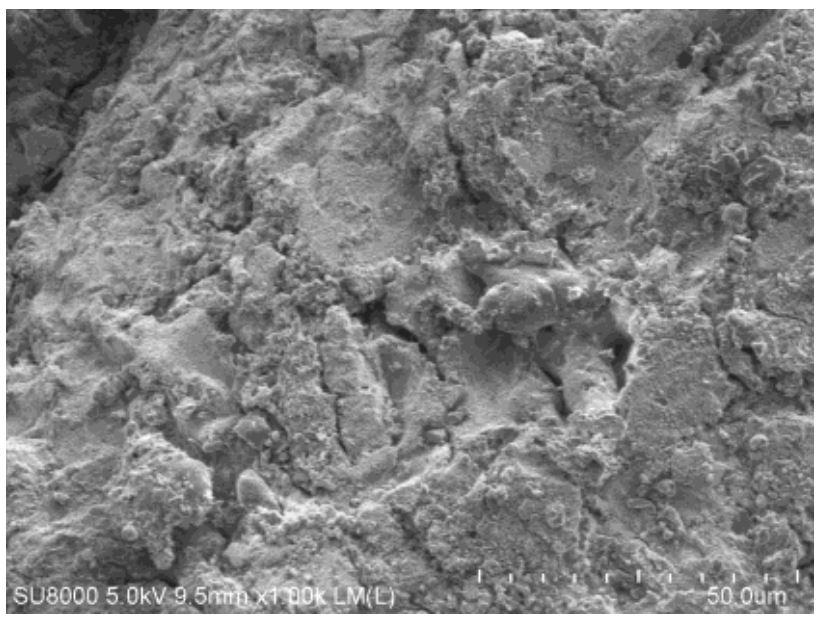

SU8000 5.0kV 9.5mm x1.00k LM(L)
50.0um

(l)

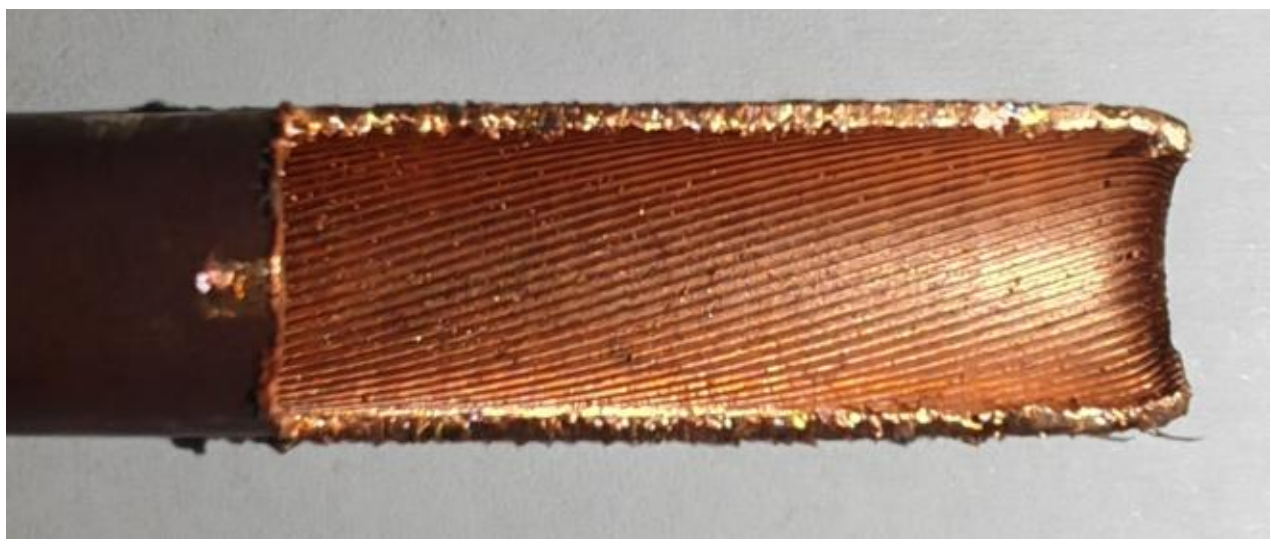

(m)

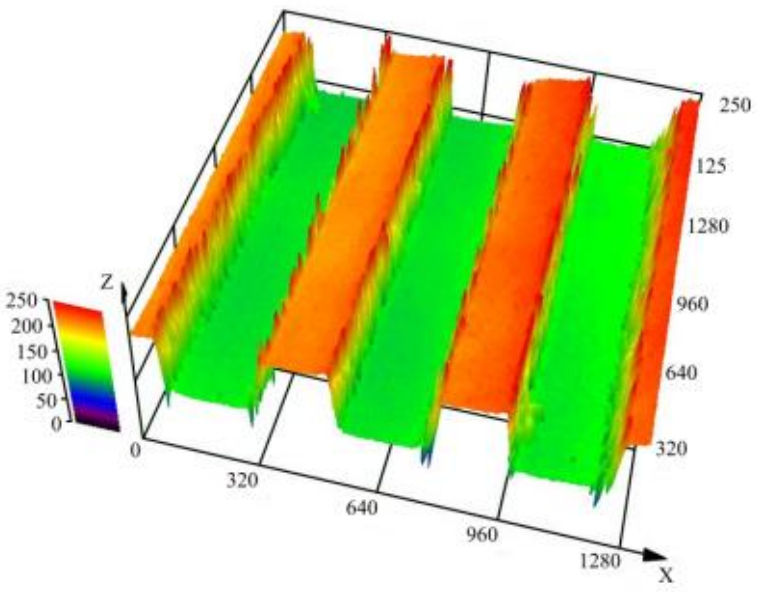

250
200
150
100
50
0
Z
0
320
640
960
1280
X
320
640
960
1280
125
250

(n)

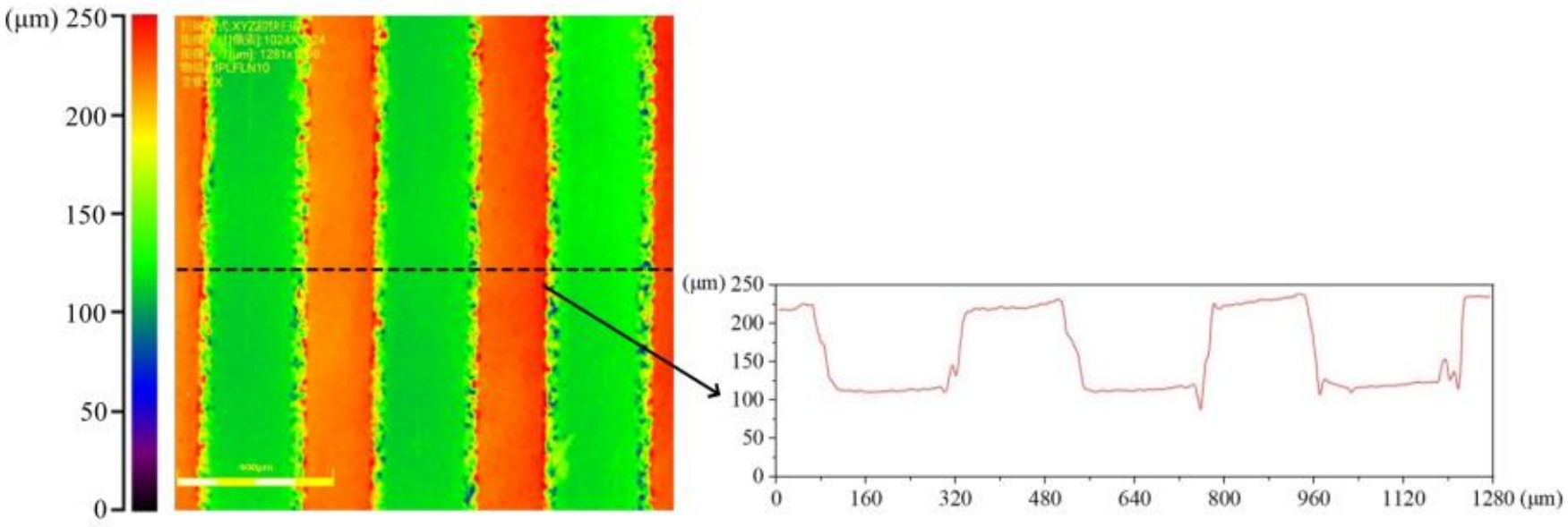

(μm)
250
200
150
100
50
0
MPLFLN10
(μm)
250 200 150 100 50 0
0 160 320 480 640 800 960 1120 1280 (μm)

(o)

Fig.2 Physical drawing of SS-E1 tube (a), three-dimensional drawing (b) and contour drawing (c) of inner surface; detail view of the bottom of the reticulated threads of SS-E1 tube (d) and SS-E2 tube (e), detail view of the top of the tabs for SS-E1 tube (f) and SS-E2 tube (g); physical drawing of SS-E3 tube (h), three-dimensional drawing (i), contour drawing (j) and detail view of the inner surface (100x (k) and 1000x (l)); physical drawing of Cu-MF tube (m), three-dimensional drawing (n) and contour drawing (o).

Table 2 Statistics of surface structure parameters of six test tubes

| Tube | SS-E1 | SS-E2 | SS-E3 | SS-ST | Cu-MF | Cu-ST |
| --- | --- | --- | --- | --- | --- | --- |
| Diameter (mm) | 9.52 | 9.52 | 9.52 | 9.52 | 9.52 | 9.52 |
| Thickness (mm) | 0.6 | 0.6 | 0.6 | 0.6 | 0.6 | 0.6 |
| Length (mm) | 2000 | 2000 | 2000 | 2000 | 2000 | 2000 |
| Fin height (mm) | 0.2 | 0.2 | 0.1 | - | 0.12 | - |
| Fin width (top) (mm) | 0.4 | 0.4 | 0.2 | - | 0.17 | - |
| Fin width (base) (mm) | 0.7 | 0.7 | 0.28 | - | 0.22 | - |
| Fin pitch (mm) | 0.1 | 0.1 | 0.05 | - | 0.2 | - |
| Helix angle (°) | ±30 | ±30 | ±15 | - | 15 | - |
| Material | stainless steels | stainless steels | stainless steels | stainless steels | copper | copper |

## 1.3 Test conditions

This study examines the flow boiling heat transfer characteristics of six test tubes utilizing refrigerant R32. The variables studied primarily include mass fluxes, saturation temperature, and vapor quality. Table 3 presents all experimental conditions.

Under the variable mass flux conditions, the saturation temperature of the refrigerant was stabilized at 279 K and 283 K. The vapor quality at the inlet and outlet of the test tube in the experimental section was controlled at 0.2 and 0.8, respectively. Mass fluxes ranged from 100 to 310 $kg/m^2s$, and the heat flux ranges were 19.38~59.76 $kW/m^2$ (279 K) and 18.34~58.33 $kW/ m^2$ (283 K).

Under the variable average vapor quality conditions, the saturation temperature of the refrigerant was maintained at 279 K. Mass fluxes were set at 100, 200, and 300 $kg/m^2s$. The difference between inlet and outlet vapor quality was fixed at 0.2, and the average vapor quality varied between 0.2 and 0.8. The heat flux ranges corresponding to the three mass fluxes (100, 200, and 300 $kg/m^2s$) were 6.11~6.32 $kW/m^2$, 12.53~12.74 $kW/m^2$, and 18.34-18.96 $kW/m^2$, respectively.

Table 3 Statistics of all experimental conditions

| Tube | Refrigerant | Condition | $T_{sat}$/(K) | $x_{in}$ | $x_{out}$ | $G_{ref}$/[kg/($m^2$s)] | $q$/(kW/$m^2$) |
|---|---|---|---|---|---|---|---|
| SS-E1<br>SS-E2<br>SS-E3<br>SS-ST<br>Cu-MF<br>Cu-ST | R32 | flow boiling | 279 | 0.2 | 0.8 | 100~310 | 19.38~59.76 |
| | | | | 0.1~0.7 | 0.3~0.9 | 100<br>200<br>300 | 6.11~6.32<br>12.53~12.74<br>18.38~18.96 |
| | | | 283 | 0.2 | 0.8 | 100~300 | 18.34~58.33 |

# 2 Results and Discussion

## 2.1 Reliability analysis

To evaluate the accuracy and credibility of the test bench, repeatability experiments and single-phase tests were carried out using Cu-ST tube as the study object.

The repeatability experiments involved three sets of flow boiling tests under identical varying mass flux conditions, with each set performed five days apart. The results are shown in Fig. 3 (a). When using the first experiment as a benchmark, the utmost bias of HTCs was 208.4 W/$m^2$K. Additionally, the deviation of all the data points of the last two experiments compared with the first experiment stays within ±4%, demonstrating excellent repeatability of the experimental apparatus.

Furthermore, single-phase experiments were conducted using deionized water as the coolant for the refrigerant. Three models (Dittus and Boelter [33], Gnielinski [34], and Petukhov and Kirilov [35])were used to predict the Nusselt number for the experimental data. The results are shown in Fig. 3 (b), where all three models are able to predict the full range of data points within an error range of +8% to -7%. This further confirms the reliability of the test bench.

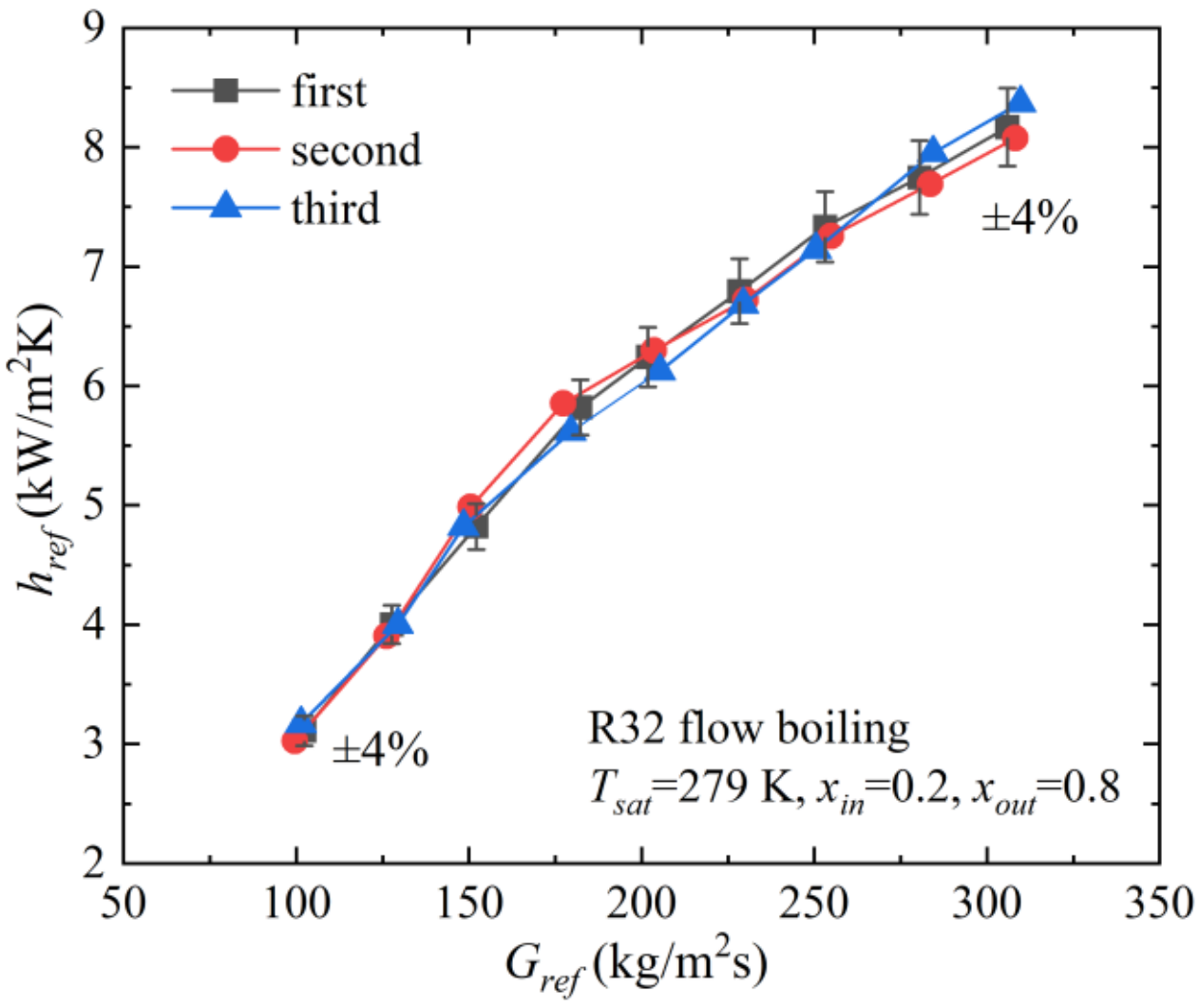

(a)

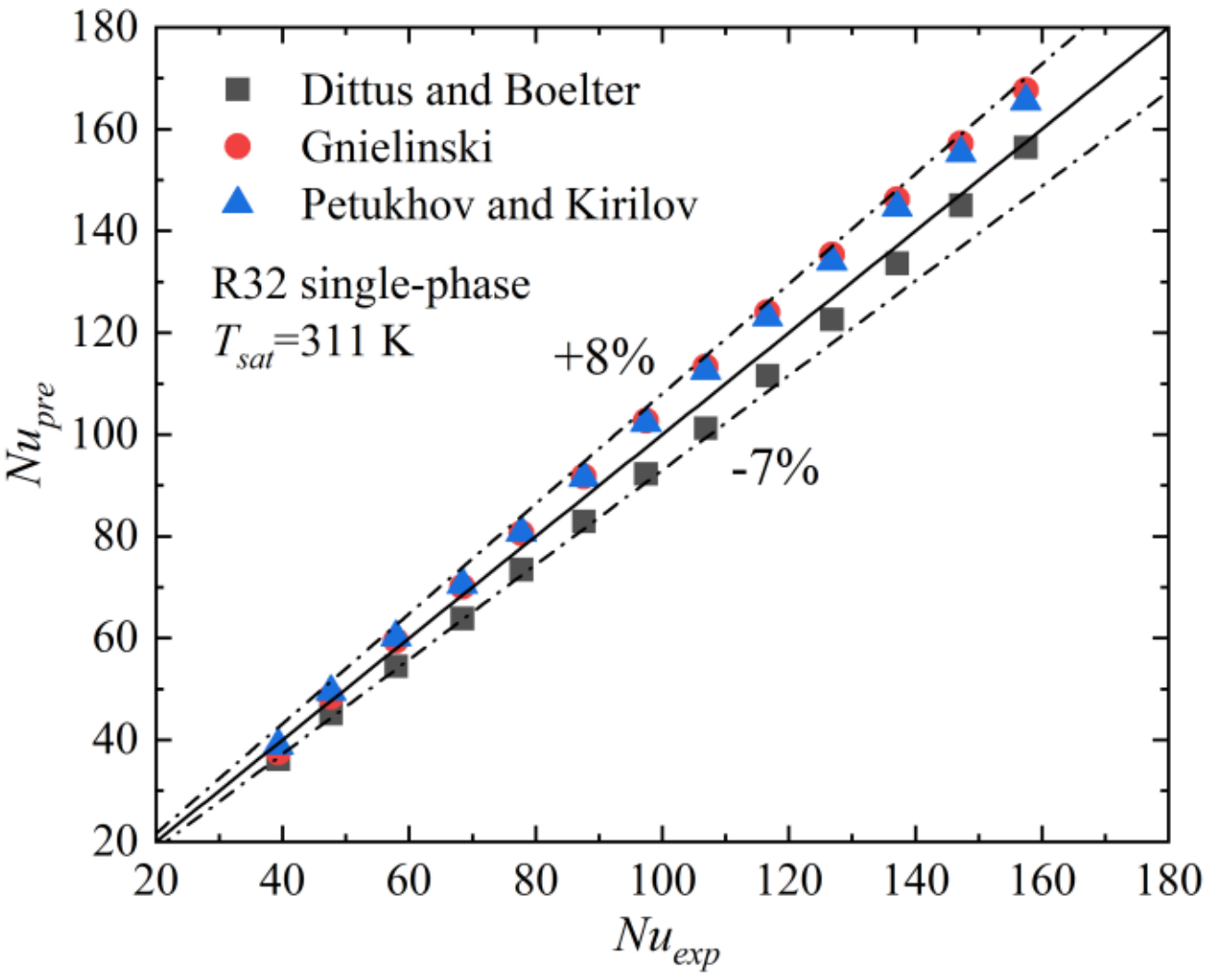

(b)

Fig.3. Reliability verification results: repeatability experimental verification (a) and single-phase heat transfer experimental verification.

## 2.2 Effect of mass fluxes

Fig. 4 (a) and (b) show the variation of the flow boiling HTCs and frictional pressure drops with mass fluxes for the six test tubes, respectively. The HTCs are positively correlated with mass fluxes. Higher mass fluxes at constant vapor quality result in increased heat fluxes on both the inside and outside of the test tube. More nucleation sites available for bubble generation were activated, intensifying the nucleate boiling process. Additionally, higher mass fluxes enhance the mixing between the two-phase fluids, increase fluid porosity, break the liquid film, reduce thermal resistance, and thereby strengthen convective boiling.

The HTCs of the two smooth tubes (SS-ST, Cu-ST) are the lowest among the six test tubes, with the HTCs of the Cu-ST tube being approximately 18% to 27% higher than SS-ST tube. This consequence mainly stems from the substantial difference in thermal conductivities between the two materials, with the thermal conductivities of copper and stainless steel tube wall materials being 379 W/mK and 16 W/mK, respectively, in this study.

The Cu-MF tube demonstrates notably higher HTCs compared to the SS-E1 and SS-E2 tubes, with values ranging from 7.83 to 12.93 $kW/m^2K$.

The HTCs of SS-E1 tube are significantly higher than SS-ST tube, approximately 34% to 79% higher. However, there is still a considerable gap compared to the Cu-MF tube. The reticulate pattern on the surface of SS-E1 tubes increases the effective heat transfer area, provides nucleation sites for bubbles generation, and promotes rapid bubble growth and timely detachment. Additionally, the reticulate pattern enhances the mixing of fluids, which increases turbulence and thereby improves heat transfer. Moreover, this structure stretches and thins the refrigerant due to surface tension, reducing the thermal resistance caused by liquid films. It also induces the refrigerant in the liquid state to wet more of the heat transfer surfaces, mitigating localized heat transfer deterioration due to drying.

The HTCs of SS-E2 tube are approximately 49% to 162% higher than those of SS-ST tube, and are close to those of Cu-MF tube, being about 6% to 13% lower. SS-E2 tube is produced by laser texturing on the SS-E1 tube, and its HTCs are improved by about 11%~24% on the basis of SS-E1 tube. The laser texturing creates tiny molten pools that increased nucleation sites for gas bubbles, leading to more intense nucleate boiling. Additionally, this treatment improves the hydrophilicity of the tube wall, effectively reducing the occurrence of localized dry-out.

The HTCs of SS-E3 tube are approximately 68% to 115% higher than those of SS-ST tube, and the highest HTC reach 17.41 $kW/m^2K$. At mass fluxes below 170 $kg/m^2s$, the HTCs of SS-E3 tube are significantly lower than Cu-MF tube. Furthermore, when the mass fluxes drop below 130 $kg/m^2s$, the HTCs of SS-E3 tube are the lowest among all enhanced tubes. The inner surface of SS-E3 tube has been sandblasted to create irregular micro-scale pits, which can enhance bubble nucleation. However, these pits are densely packed and very small. At lower fluxes, this can hinder bubble growth and detachment, causing several small bubbles to merge into larger bubble films. This can lead to localized dry-out and subsequently increase thermal resistance. At mass fluxes above 170 $kg/m^2s$, the HTCs of SS-E3 tube surpass those of Cu-MF tube, becoming the highest among all test tubes. Within a larger range of mass fluxes, higher fluid velocities lead to stronger convective heat transfer. The higher flow velocity of refrigerant scours the tube surface, resulting in greater shear stress between the liquid refrigerant and the tube surface. This shear stress facilitates the detachment of bubbles from the heat transfer surface. The sandblasted surface promotes the adhesion of the liquid refrigerant, which effectively prevents the occurrence of localized dry-out during flow boiling. Consequently, SS-E3 tube exhibits excellent boiling heat transfer performance at mass fluxes above 170 $kg/m^2s$, with HTCs significantly higher than those of Cu-MF tube.

As shown in Fig. 4 (b), the frictional pressure drops are positively correlated with the mass fluxes, and the disparity in frictional pressure drop between different test tubes increases with higher mass fluxes. The increase in mass fluxes leads to stronger heat transfer process and increase in heat flow density, which intensifies the nucleate boiling. As the mass fluxes increase, more vapor nucleation sites are activated, leading to faster bubble growth and separation from the tube wall. Additionally, disturbances between bubbles, fluid and tube wall become more pronounced. Higher flow velocity also increases the velocity gradients and shear stresses between the gas-liquid phases fluid and the tube wall, leading to stronger turbulence. All of the above reasons eventually contribute to increased frictional pressure drops.

The SS-E1 and SS-E2 tubes exhibited the highest frictional pressure drops among all the six test tubes, surpassing the SS-ST tube by 2% to 16% and 7% to 15%, respectively. The frictional pressure drops between the SS-E1 and SS-E2 tubes are very close to each other, indicating that laser texturing is not a major factor contributing to the frictional resistance. The primary factor contributing to the higher frictional resistance is the reticulate pattern structure. The frictional pressure drops in the SS-E3 tube were significantly lower than in the SS-E1 and SS-E2 tubes, but still about 2.8% to 7.8% higher than in the SS-ST tube. Compared to the SS-E1 and SS-E2 tubes, the SS-E3 tube had smaller helix angle and noticeably lower fin height in its reticulate surface texture, resulting in less resistance to fluid flow. The frictional pressure drops in the Cu-MF tube were similar the SS-E3 tube, but approximately 6% to 13% higher than the smooth copper tube (Cu-ST tube). Among all the test tubes, the smooth tubes (SS-ST and Cu-ST) exhibited the lowest frictional pressure drops.

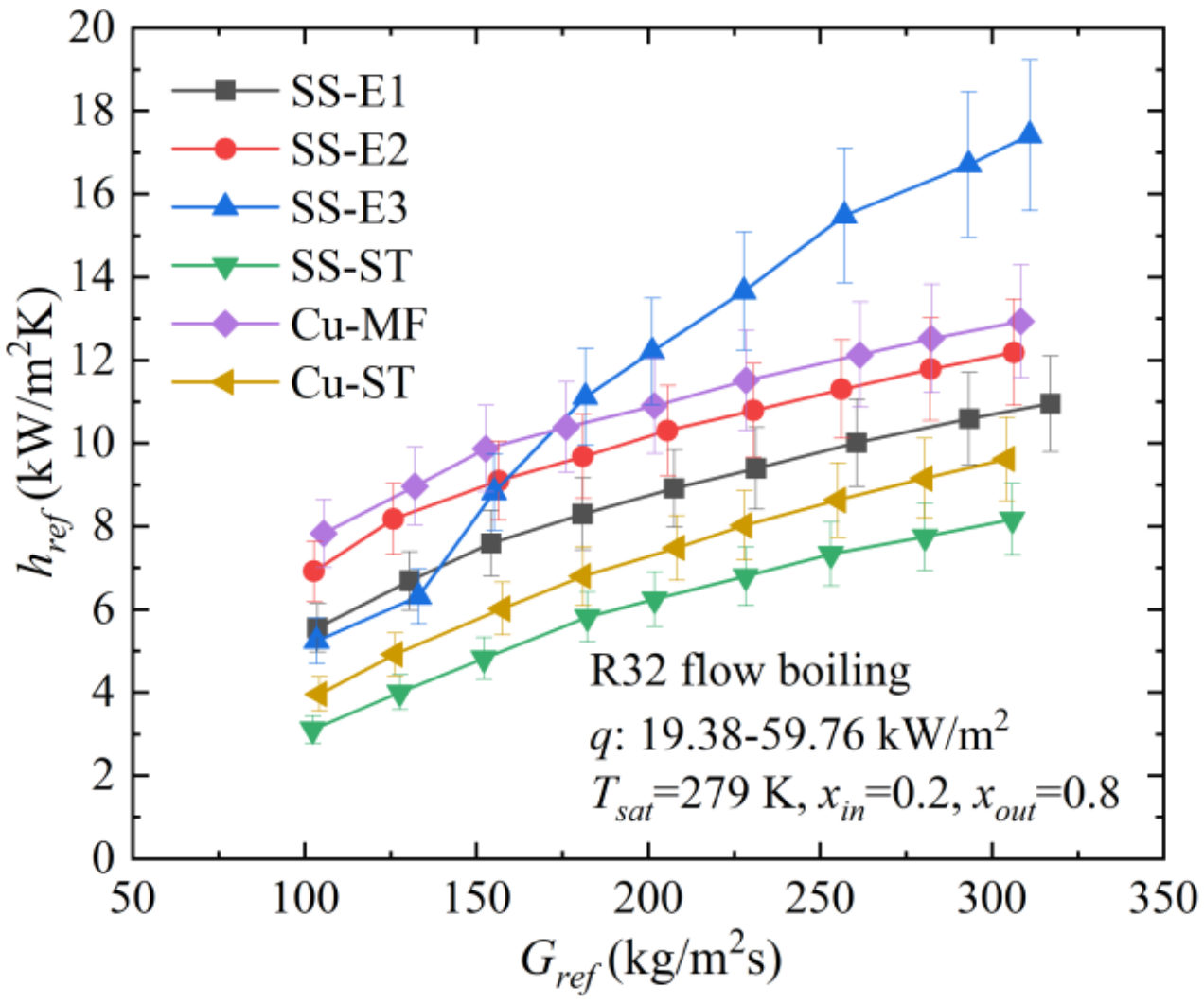

(a)

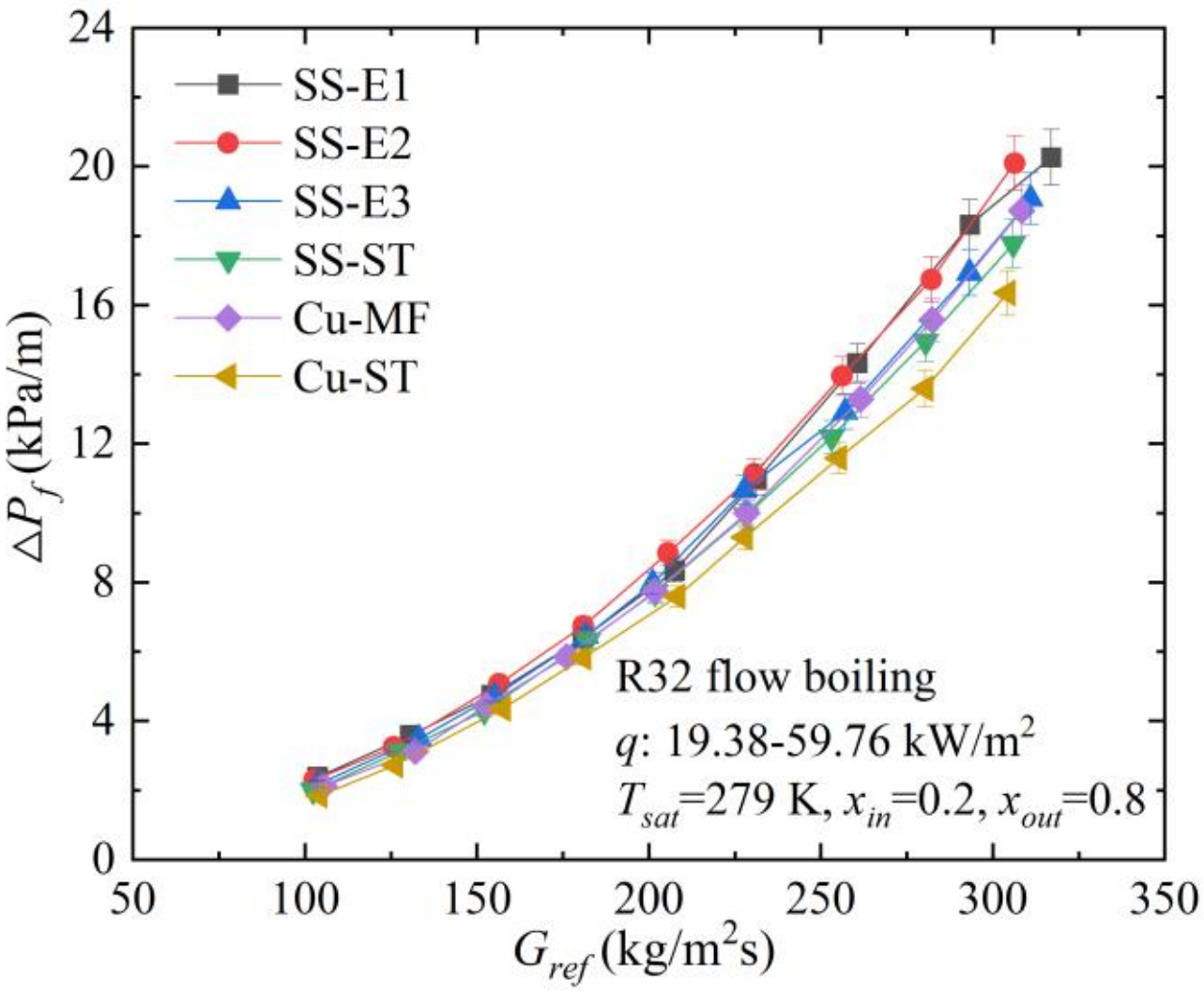

(b)

Fig. 4. Flow boiling HTCs (a) and frictional pressure drops (b) versus refrigerant mass fluxes for six test tubes

The HTC ratio ($h_{ref,e}/h_{ref,s}$), frictional pressure drop ratio（$\Delta P_{f,e}/\Delta P_{f,s}$）and performance evaluation factor ($PEF$) [3] were introduced to evaluate the performance of the enhanced tubes.

$$PEF = \frac{h_{ref,e}/h_{ref,s}}{\Delta P_{f,e}/\Delta P_{f,s}} \tag{1}$$

where, $h_{ref,e}$, $h_{ref,s}$ $\Delta P_{f,e}$, $\Delta P_{f,s}$ are the HTCs of the enhanced and smooth tubes, and the frictional pressure drops of the enhanced and smooth tubes, respectively. When performing calculations, it is important to ensure that the diameters and materials of the enhanced tubee and the smooth tube are the same. The variation relationships of $h_{ref,e}/h_{ref,s}$, $\Delta P_{f,e}/\Delta P_{f,s}$ and *PEF* are shown in Fig. 5 (a), (b) and (c). The SS-E3 tube exhibits higher heat transfer performance under high mass fluxes conditions, with $h_{ref,e}/h_{ref,s}$ and *PEF* values reaching approximately 2.2 and 2.1, respectively, the value of $\Delta P_{f,e}/\Delta P_{f,s}$ is small, with a maximum of only 1.078. The *PEF*s of the enhanced tubes are all greater than 1, indicating that the increase in HTCs outweighs the rise in frictional pressure drops.

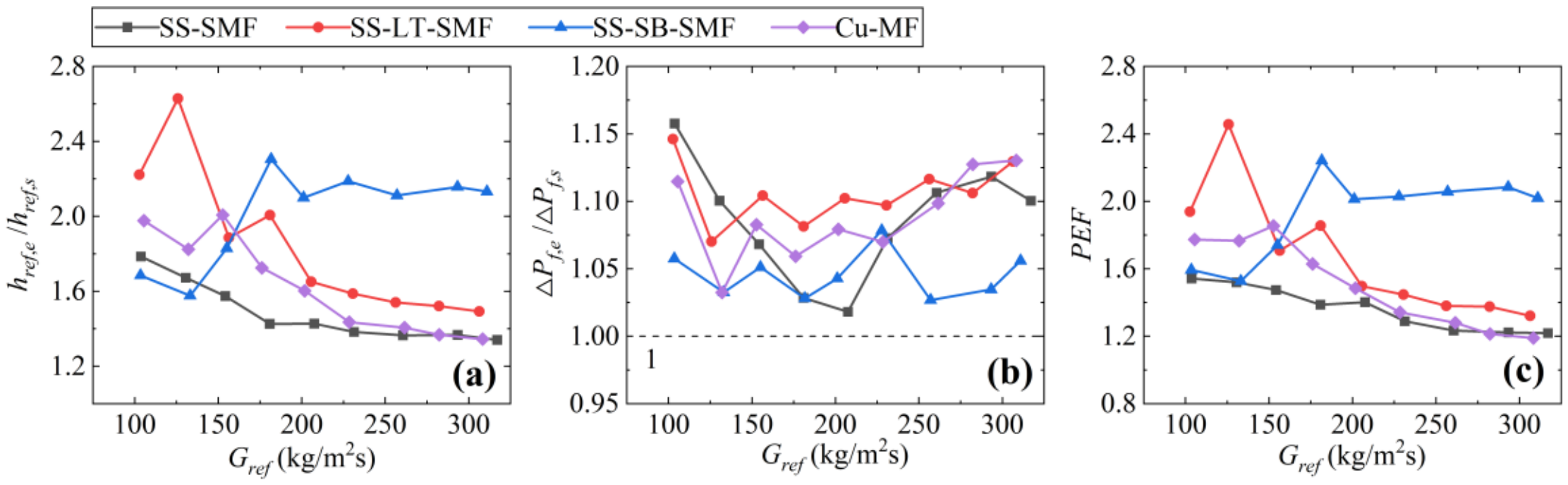

Fig. 5. Flow boiling $h_{ref,e}/h_{ref,s}$ (a), $\Delta P_{f,e}/\Delta P_{f,s}$ (b) and *PEF* (c) for four enhanced tubes

## 2.3 Effect of vapor quality

Under three different mass fluxes (100, 200 and 300 kg/m$^2$s), the variation of HTCs for six test tubes with average vapor quality is shown in Fig. 6. At all three mass flux conditions, the SS-ST tube exhibits the lowest HTCs, followed by the Cu-ST tube, and then the SS-E1 tube. The ranking of HTCs for the SS-E2, SS-E3, and Cu-MF tubes varies depending on the mass flux conditions. At $G_{ref}$ = 100 kg/m$^2$s, the Cu-MF tube has the highest HTCs, followed by the SS-E2 tube and then the SS-E3 tube. At $G_{ref}$ = 200 kg/m$^2$s, the Cu-MF and SS-E3 tubes exhibit the highest HTCs, with the values being quite similar, followed by the SS-E2 tube. At $G_{ref}$ = 300 kg/m$^2$s, the HTCs of the SS-E3 tube are significantly higher than those of the SS-E2 and Cu-MF tubes. This indicates that, under high mass flux conditions, the SS-E3 tube demonstrates superior enhanced heat transfer performance, consistent with the conclusions drawn in Section 3.2, "Effect of mass fluxes." Additionally, the HTCs of the SS-E2 and Cu-MF tubes are very close, suggesting that at a mass flux of 300 kg/m$^2$s, both the SS-E2 and SS-E3 tubes could serve as potential substitutes for the Cu-MF tube from the perspective of boiling heat transfer.

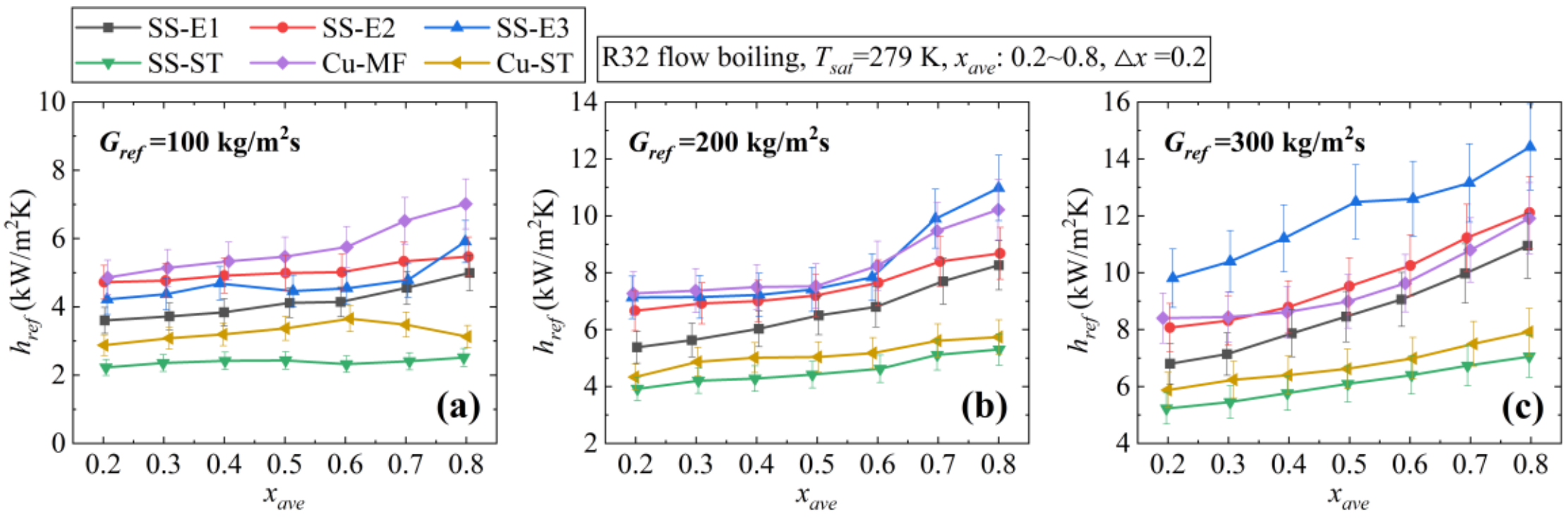

Fig.6 Variation of HTCs with average vapor quality for six test tubes at three mass fluxes (100 kg/m$^2$s (a), 200 kg/m$^2$s (b) and 300 kg/m$^2$s (c))

Fig. 7 illustrates how the HTCs of six test tubes (SS-E1, SS-E2, SS-E3, SS-ST, Cu-MF, and Cu-ST) vary with average vapor quality under three different mass flux conditions. At $G_{ref}$ = 100 kg/m$^2$s, the impact of changes in vapor quality on the HTCs is minimal. This is due to the fact that, at lower mass fluxes, the two-phase refrigerant flow within the tubes remains relatively stable, primarily characterized by stratified flow and stratified wavy flow. As the vapor quality rises, the thickness of the liquid film diminishes, resulting in a progressive rise of the HTCs.

At $G_{ref}$ = 200/300 kg/m$^2$s, the HTCs of all six tubes increase with higher average vapor quality. This trend is more noticeable at higher vapor quality levels. The observed enhancement stems from the transition of refrigerant flow from stratified wavy flow to slug flow and annular flow under conditions of higher mass fluxes. Consequently, as average vapor quality rises, there is a notable increase in HTCs. This effect is more pronounced in enhanced tubes compared to smooth tubes due to the surface structures in enhanced tubes facilitating the transition to slug and annular flow at lower vapor quality conditions.

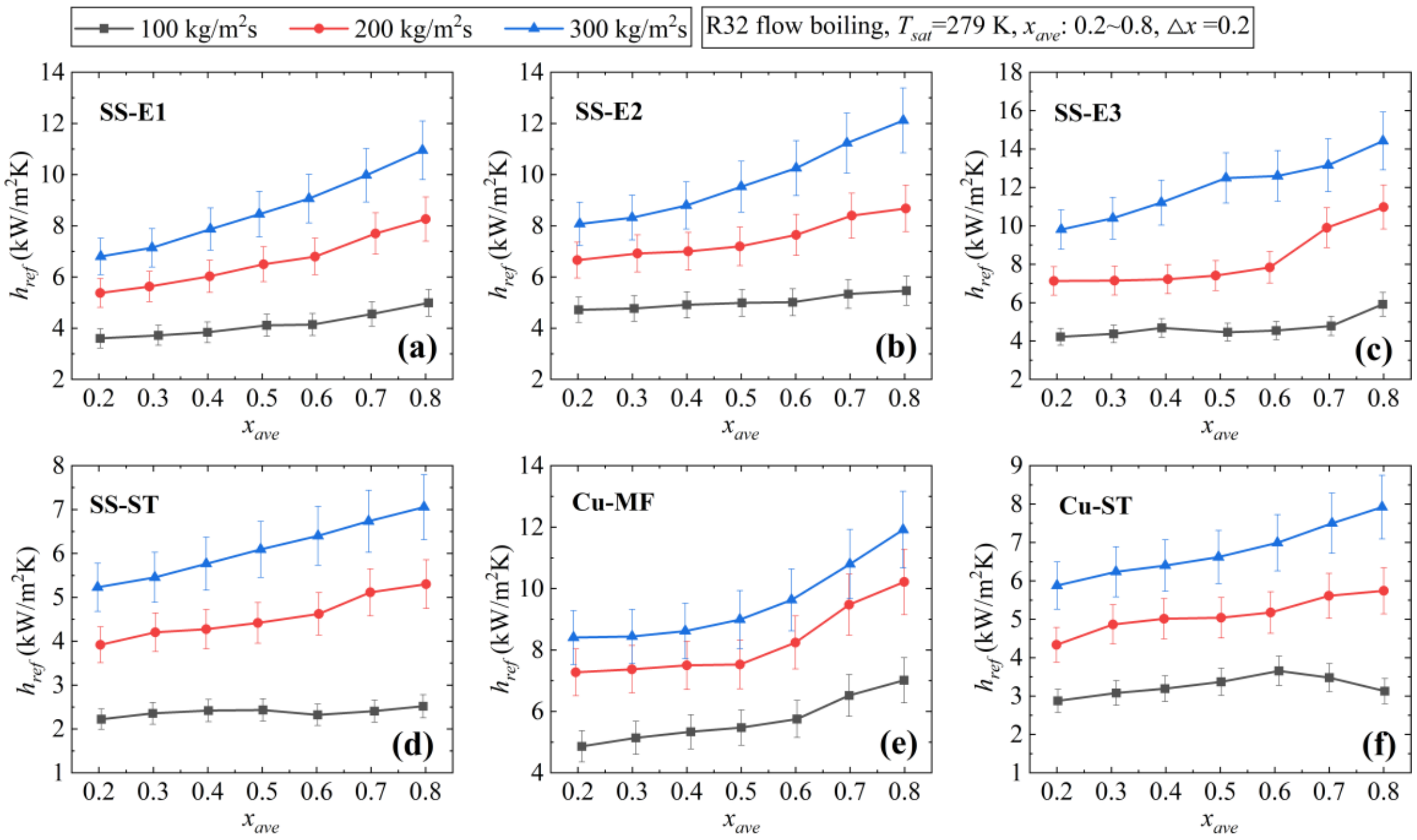

Fig. 7 HTCs versus average vapor quality for six test tubes (SS-E1 (a), SS-E2 (b), SS-E3 (c), SS-ST (d), Cu-MF (e), Cu-ST (f)) at three mass fluxes

Fig. 8 illustrates the variation of frictional pressure drops with average vapor quality for the six test tubes under three different mass flux conditions. Frictional pressure drops increase as average vapor quality rises. Higher vapor quality corresponds to lower average density of fluid, which in turn leads to higher fluid velocities at a constant mass flux. The increased vapor velocity magnifies the velocity difference across the gas-liquid fluid, thereby elevating the shear stress at the interface. Furthermore, the higher velocities inevitably induce greater turbulence, resulting in increased frictional pressure drops.

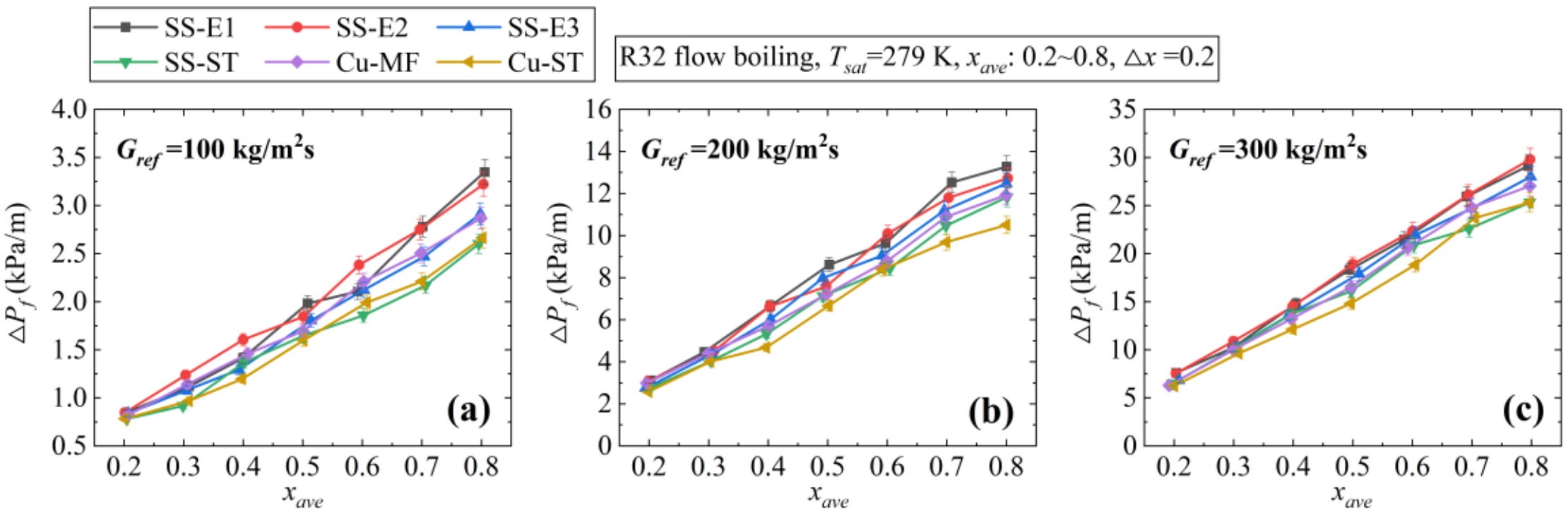

Fig. 8 Variation of frictional pressure drops with average vapor quality for six test tubes at three mass fluxes (100 kg/m$^2$s (a), 200 kg/m$^2$s (b) and 300 kg/m$^2$s (c))

## 2.4 Effect of saturation temperature

Fig. 9 shows the variation of HTCs with mass fluxes for six test tubes at two saturation temperatures (279 K and 283 K). The HTCs of SS-ST and Cu-ST tubes show minimal sensitivity to changes in saturation temperature. In contrast, the HTCs of the SS-E1, SS-E2, SS-E3 and Cu-MF tubes exhibit greater sensitivity, attributed to their surface structure, with higher HTCs observed at 283 K. As saturation temperature increases, the latent heat of vaporization decreases, leading to higher gas content and stronger scouring effects on the liquid film. Furthermore, the density and viscosity of the liquid decrease, resulting in faster velocities. This increase in velocity enhances turbulence, thereby strengthening convective heat transfer. Higher saturation temperatures also promote molecular activation within the work mass, reducing the wall superheat required for nucleate boiling. This phenomenon facilitates greater activation of vaporized cores, thereby enhancing nucleate boiling.

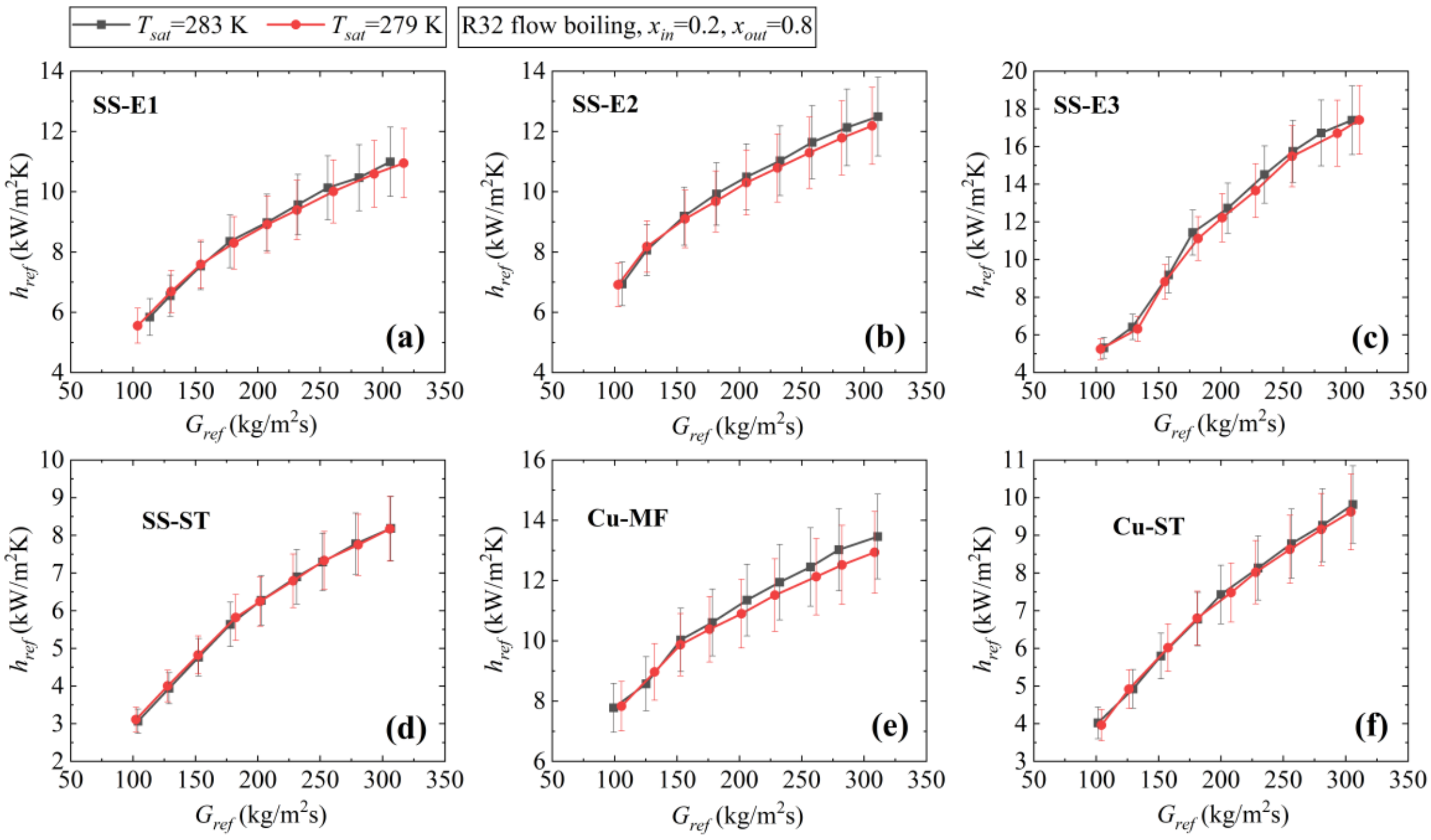

Fig. 9 Variation of HTCs with mass fluxes for six test tubes (SS-E1 (a), SS-E2 (b), SS-E3 (c), SS-ST (d), Cu-MF (e), Cu-ST (f)) at two saturation temperatures (279 K and 283 K), respectively

Fig. 10 illustrates the variation of frictional pressure drops with mass fluxes for six test tubes at two saturation temperatures (279 K and 283 K). Frictional pressure drops decrease with increasing saturation temperature. This trend can be attributed to several factors: as saturation temperature rises, the density of the gas phase increases while that of the liquid phase decreases. Consequently, the gas flow velocity decreases and the liquid flow velocity increases, narrowing the velocity difference between the gas-liquid fluid and thereby reducing shear forces, which in turn decreases the frictional pressure drop. Additionally, the viscosity of the liquid phase decreases alongside surface tension, resulting in weakened fluid disturbance and reduced friction between the liquid refrigerant and the heat transfer surface. This contributes to a decrease in energy loss between the fluid mass and the wall.

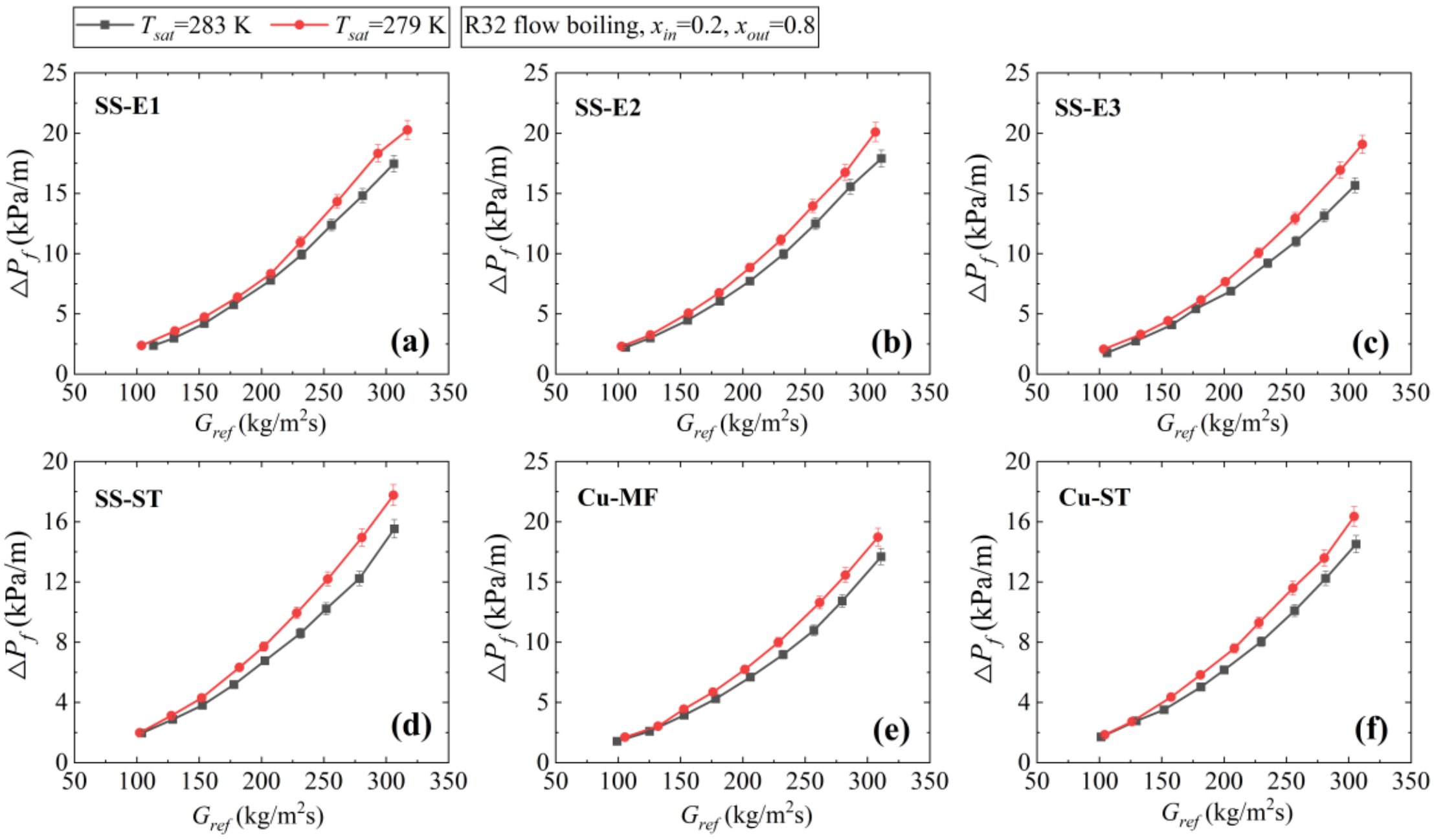

Fig. 10 Variation of flow boiling frictional pressure drops with mass fluxes for six test tubes (SS-E1 (a), SS-E2 (b), SS-E3 (c), SS-ST (d), Cu-MF (e), Cu-ST (f)) at two saturation temperatures (279 K and 283 K), respectively

## 2.5 HTC correlation development

Six empirical correlations (Gungor and Winterton[36], Liu and Winterton[37], Tran et al.[38], Lazarek and Black[39], Kandlikar[40], and Sun and Mishima[41]) suitable for predicting the HTCs of smooth tube were selected. Initially, these correlations were employed to predict the HTCs for SS-ST and Cu-ST tubes, and the most accurate correlation was determined. This chosen correlation was subsequently used for a primary prediction of the HTCs for four enhanced tubes. Based on these predictions, the correlation was further refined to develop an empirical model specifically tailored for predicting the flow boiling HTCs of the four enhanced tubes.

The six s are detailed in Table 5.

Table 5 Specifics of the six boiling HTC correlations

| Pesenter | Content of correlations |
| --- | --- |
| Gungor and Winterton[36] | $h_o = Eh_{cb} + Sh_{nb}$<br>$h_{cb} = 0.023\,\mathrm{Re}_{lo}^{0.8}\,\mathrm{Pr}_l^{0.4}\,\frac{k_l}{d_h}, Re_{lo} = \frac{Gd_h}{\mu_l}$<br>$h_{nb} = 55P_r^{0.12}\left(-\log_{10} P_r\right)^{-0.55} M^{-0.5} q^{\frac{2}{3}}$<br>$S = \frac{1}{1 + 1.15 \times 10^{-6} E^2 Re_l^{1.17}}$<br>$E = 1 + 24000Bo^{1.16} + 1.37\left(\frac{1}{X_{tt}}\right)^{0.86}$<br>$X_{tt} = \left(\frac{1-x}{x}\right)^{0.9}\left(\frac{\rho_v}{\rho_l}\right)^{0.5}\left(\frac{\mu_l}{\mu_v}\right)^{0.1}, Bo = \frac{q}{Gh_{lv}}$ |
| Liu and Winterton[37] | $h_o = \left[\left(Eh_{cb}\right)^2 + \left(Sh_{nb}\right)^2\right]^{\frac{1}{2}}$<br>$h_{cb} = 0.023\,\mathrm{Re}_{lo}^{0.8}\,\mathrm{Pr}_l^{0.4}\,\frac{k_l}{d_h}, Re_{lo} = \frac{Gd_h}{\mu_l}$<br>$h_{nb} = 55P_r^{0.12}\left(-\log_{10} P_r\right)^{-0.55} M^{-0.5} q^{\frac{2}{3}}, P_r = \frac{P_{sat}}{P_{crit}}$<br>$Fr_{lo} = \frac{G^2}{gd_h\rho_l^2}$<br>$Fr_{lo} \geq 0.05:\ E = \left[1 + x\,\mathrm{Pr}_l\left(\frac{\rho_l}{\rho_v} - 1\right)\right]^{0.35}$<br>$S = \left(1 + 0.055E^{0.1}\,\mathrm{Re}_{lo}^{0.16}\right)^{-1}$<br>$Fr_{lo} < 0.05:\ E = Fr_{lo}^{0.1-2Fr_{lo}} \cdot \left[1 + x\,\mathrm{Pr}_l\left(\frac{\rho_l}{\rho_v} - 1\right)\right]^{0.35}$<br>$S = Fr_{lo}^{\frac{1}{2}} \cdot \left(1 + 0.055E^{0.1}\,\mathrm{Re}_{lo}^{0.16}\right)^{-1}$ |
| Tran et al.[38] | $h = 840000Bo^{0.6}We_l^{0.3}\left(\frac{\rho_l}{\rho_v}\right)^{-0.4}$<br>$Bo = \frac{q}{h_{lv}G}, We_l = \frac{G^2 d}{\rho_l \sigma}$ |
| Lazarek and Black[39] | $h_{tp} = 30\,\mathrm{Re}_{LO}^{0.857}\,Bo^{0.714}\left(\frac{k_l}{d}\right)$<br>$\mathrm{Re}_{lo} = \frac{Gd}{\mu_l}, Bo = \frac{q}{h_{lv}G}$ |
| Kandlikar[40] | $h_o = MAX\left(h_{cb}, h_{nb}\right)$<br>$Co < 0.65: h_{cb} = h_{lo} \cdot [1.136Co^{-0.9}(25Fr_{lo})^{0.3} + 667.2Bo^{0.7}]$<br>$Co > 0.65: h_{nb} = h_{lo} \cdot [0.6683Co^{-0.2}(25Fr_{lo})^{0.3} + 1058Bo^{0.7}]$<br>$h_{lo} = 0.023 \operatorname{Re}_{lo}^{0.8} \operatorname{Pr}_l^{0.4} \frac{k_l}{d_h}$<br>$Co = \left(\frac{1-x}{x}\right)^{0.8} \left(\frac{\rho_v}{\rho_l}\right)^{0.5}, Fr_{lo} = \frac{G^2}{g d_h \rho_l^2}, Bo = \frac{q}{G h_{lv}}$ |
| Sun and Mishima[41] | $h = \frac{6 \operatorname{Re}_{lo}^{1.05} Bo^{0.54}}{We_l^{0.191} \left(\rho_l / \rho_v\right)^{0.142}} \left(\frac{k_l}{d_h}\right)$<br>$\operatorname{Re}_{lo} = \frac{Gd}{\mu_l}, Bo = \frac{q}{h_{lv} G}, We_l = \frac{G^2 d}{\rho_l \sigma}$ |

The prediction results of the six correlations for the HTCs of the two smooth tubes are shown in Fig. 11. In order to quantify the prediction accuracy of the correlations, mean relative error (MRE) and mean absolute error (MAE) are introduced, and the formulas are shown below:

$$MRE = \frac{1}{n} \sum_{i=1}^{n} \left( \frac{h_{pre}}{h_{exp}} - 1 \right) \times 100\% \tag{2}$$

$$MAE = \frac{1}{n} \sum_{i=1}^{n} \left| \frac{h_{pre}}{h_{exp}} - 1 \right| \times 100\% \tag{3}$$

Table 7 summarizes the MRE and MAE of predicted HTCs for two smooth tubes using six correlations. The Liu and Winterton [37] correlation exhibited the best prediction accuracy, with 86% of data points predicted within a ±20% error. Specifically, MRE and MAE values were 2.24% and 12.44%, respectively.

The Gungor and Winterton [36] correlation also showed relatively high accuracy, predicting 74% of data points within ±20% error, with 88% falling within the range of -20% to +40% error.

Tran et al. [38] correlation exhibits higher accuracy in predicting HTCs under variable mass flux conditions. However, it generally underestimates the HTC data points under varying average vapor quality conditions. Across all operating conditions, 90% of the data points fall within the -40% to +20% error range.

Lazarek and Black [39] correlation tends to overestimate the HTCs under variable mass flux conditions and underestimate them under variable vapor quality conditions. It demonstrates a predictive accuracy where 94% of the data points fall within a ±40% error range.

In contrast, the Kandlikar [40] and Sun and Mishima [41] correlations showed poorer prediction accuracy, with only 42% and 33% of data points falling within ±30% error, respectively.

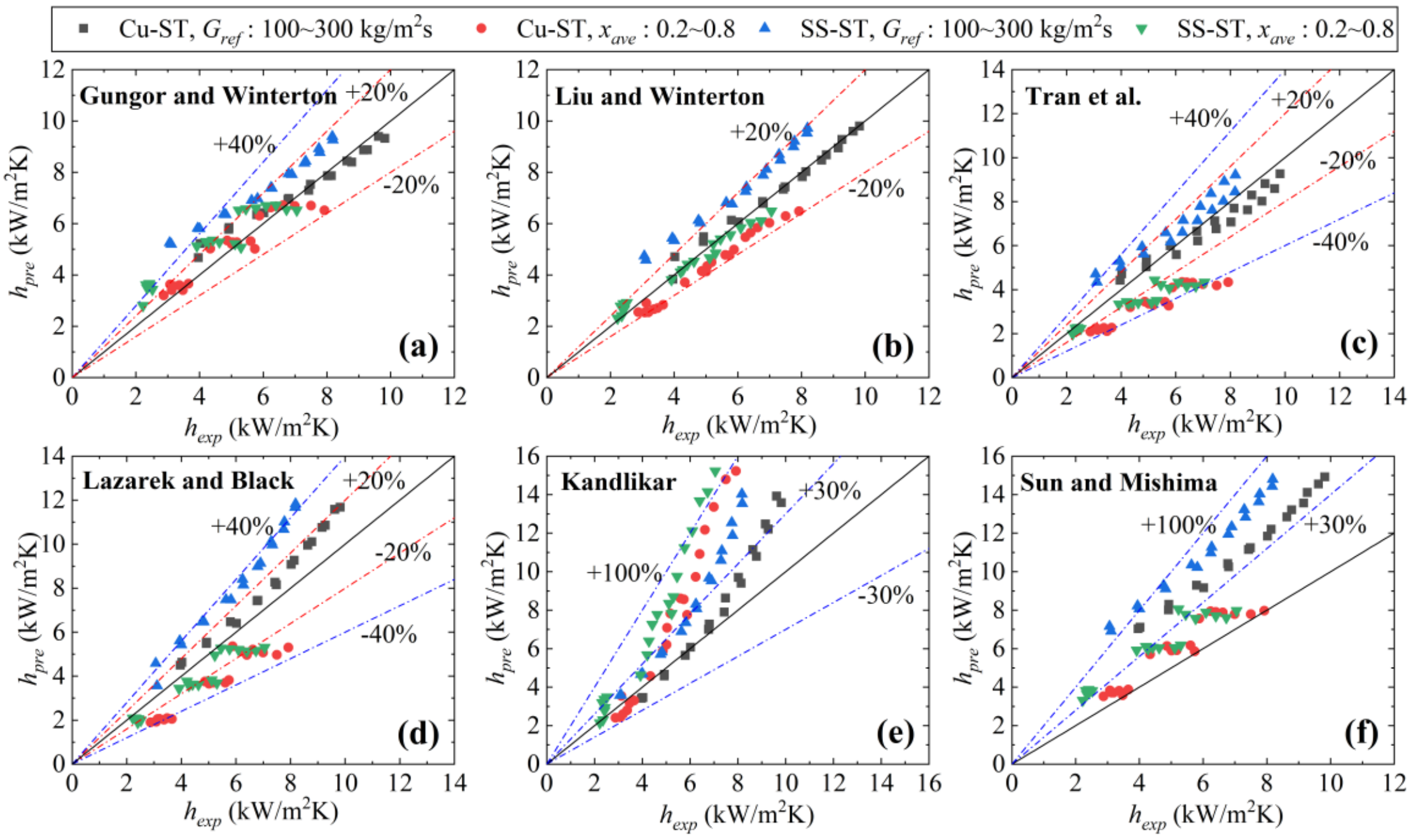

Fig. 11. The results of six correlations to predict the flow boiling HTCs for two smooth tubes (SS-ST and Cu-ST tubes): (a) Gungor and Winterton [36], (b) Liu and Winterton [37], (c) Tran et al. [38], (d) Lazarek and Black [39], (e) Kandlikar [40] and (f) Sun and Mishima [41]

Table. 7 Prediction error of boiling HTCs for two smooth tubes (SS-ST and Cu-ST tubes) by six correlations

| | Gungor and Winterton[36] | Liu and Winterton[37] | Tran et al.[38] | Lazarek and Black[39] | Kandlikar[40] | Sun and Mishima[41] |
| --- | --- | --- | --- | --- | --- | --- |
| MRE | 14.25% | 2.24% | -11.40% | -0.41% | 43.86% | 48.64% |
| MAE | 16.77% | 12.44% | 24.64% | 23.73% | 44.58% | 48.64% |

Among the six correlations mentioned earlier, the Liu and Winterton [37] correlation demonstrated the highest accuracy in predicting flow boiling HTC for two smooth tubes. Therefore, this correlation was selected for adjustment to derive a suitable correlation for predicting flow boiling HTCs for four enhanced tubes (SS-E1, SS-E2, SS-E3, and Cu-MF).

To understand the adjustments needed, primary predictions of HTCs for the enhanced tubes were conducted using the uncorrected correlation, and the results are presented in Fig. 12. According to these preliminary predictions, it is indicated that the HTC values predicted for the enhanced tubes are lower than the actual experimental values. Specifically, the predicted deviations of HTCs for SS-E1, SS-E2, SS-E3, and Cu-MF tubes range from -10% to -50%, -20% to -55%, -10% to -60%, and -25% to -65%, respectively. These deviations are more significant under variable average vapor quality conditions compared to variable mass flux conditions. Notably, predictions deviate more under high vapor quality conditions, with this effect being particularly pronounced for SS-E1, SS-E2, and Cu-MF tubes.

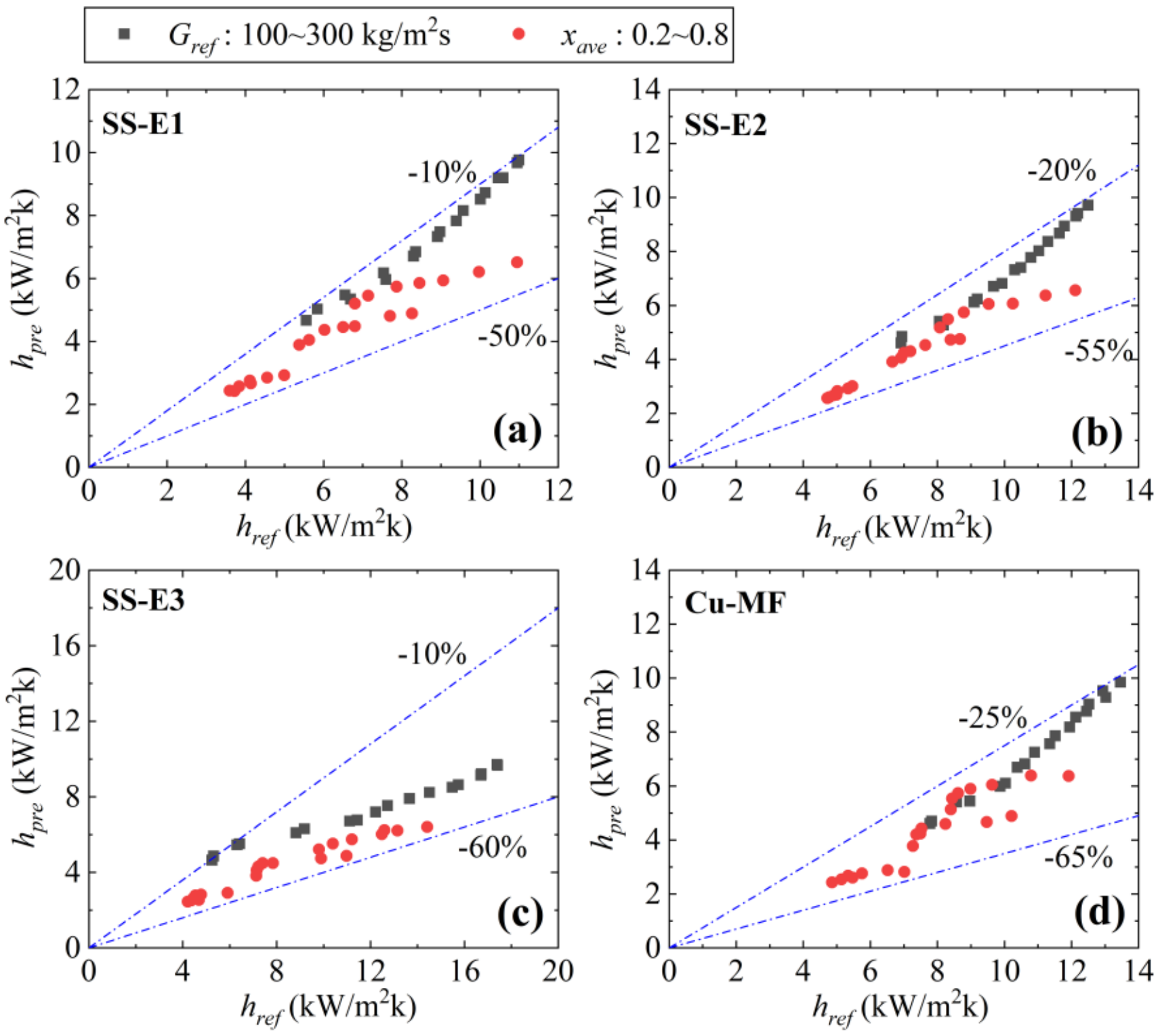

Fig. 12 Primary prediction of HTCs for four enhanced tubes (SS-E1 (a), SS-E2 (b), SS-E3 (c), Cu-MF (d)) by Liu and Winterton [37] correlation

In order to derive an empirical correlation suitable for predicting flow boiling HTCs for the SS-E1, SS-E2, SS-E3 and Cu-MF tubes, based on the preliminary predictions using the correlation by Liu and Winterton [37], this study performed the following modifications to the correlation: To address the issue of underestimation of HTCs under high vapor quality conditions, an additional term $(x_{ave}/\Delta x)^n$ was introduced for correction. Furthermore, to rectify the overall underestimation of HTC predictions, a leading coefficient $K$ was introduced.

The modified correlation is presented as follows:

$$h_o = K\left(\frac{x_{ave}}{\Delta x}\right)^n \left[\left(Eh_{cb}\right)^2 + \left(Sh_{nb}\right)^2\right]^{\frac{1}{2}} \tag{4}$$

Through fitting, the exponent $n$ in the term $(x_{ave}/\Delta x)^n$ was found to be 1/5. The leading coefficients K for SS-E1, SS-E2, SS-E3, and Cu-MF tubes were determined as 1.195, 1.405, 1.563, and 1.525, respectively. Fig. 13 illustrates the predictive results of the modified correlation for the HTCs of the SS-E1, SS-E2, SS-E3 and Cu-MF tubes. Table 8 shows the prediction deviations of the new correlation for the HTCs of the four enhanced tubes. The modified correlation predicts 96.8% of the data points for four enhanced tubes within a ±20% error range, the MRE and MAR are -2.85% and 8.01%, respectively.

The modified correlation exhibits higher prediction accuracy for SS-E1 and SS-E2 tubes, predicting all data points within a ±20% error range. Specifically, for the SS-E1 tube, the MRE and MAR of the predicted HTCs are -4.14% and 4.47%, respectively. For the SS-E2 tube, the MRE and MAR are -3.37% and 5.71%, respectively.

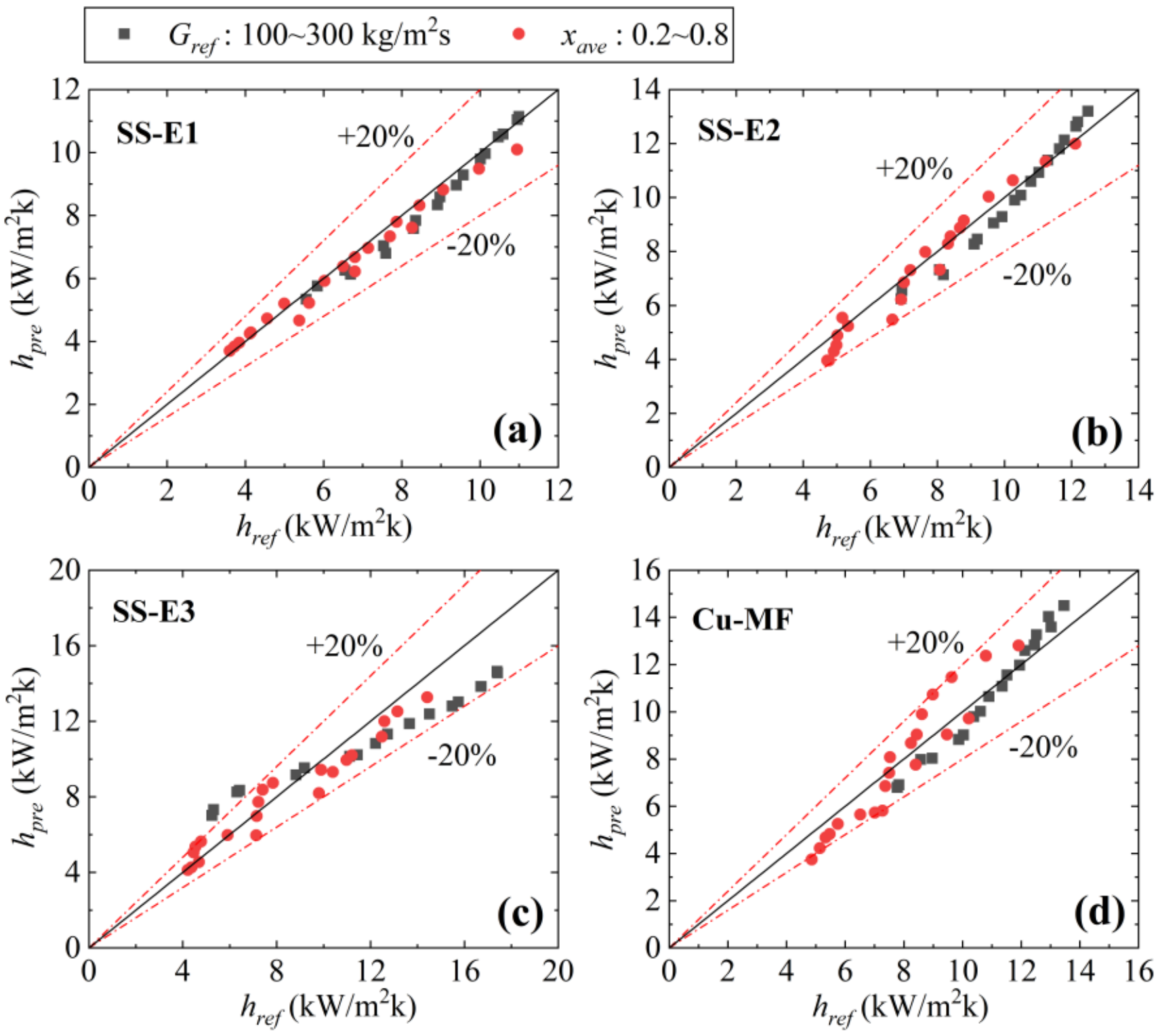

Fig. 13 Preliminary prediction of HTCs for four enhanced tubes (SS-E1 (a), SS-E2 (b), SS-E3 (c), Cu-MF (d)) by Liu and Winterton [37] correlation

Table 8 Prediction deviations of the new correlation formula for HTCs of four enhanced tubes

| | SS-E1 | SS-E2 | SS-E3 | Cu-MF | All enhanced tubes |
| --- | --- | --- | --- | --- | --- |
| MRE | -4.14% | -3.37% | -1.35% | -2.54% | -2.85% |
| MAE | 4.47% | 5.71% | 12.73% | 9.16% | 8.01% |

# 3 Conclusions

This study investigates the boiling heat transfer characteristics of refrigerant R32 within different heat transfer tubes, including reticulate-1 tube (SS-E1 tube), reticulate-1/laser-texturing tube (SS-E2 tube), reticulate-2/sandblasting tube (SS-E3 tube), and smooth tube (SS-ST tube), all made of stainless steel, as well as the micro-fin tube (Cu-MF tube) and smooth tube (Cu-ST tube) made of copper. The primary conclusions are as follows:

(1) The HTCs and frictional pressure drops both increase with the rise in mass flux and vapor quality. A higher saturation temperature results in higher HTCs and lower frictional pressure drops. Enhanced tubes consistently exhibit higher HTCs compared to smooth tubes.

(2) Laser texturing of the SS-E1 tube to create the SS-E2 tube resulted in an 11% to 24% increase in HTCs compared to the SS-E1 tube. This improvement is primarily attributed to the increased number of bubble nucleation sites introduced due to the laser texturing process.

(3) Under low mass flux conditions, bubbles on the sandblasting surface tend to adhere to the wall, forming a vapor film that increases thermal resistance. However, this issue is significantly mitigated at higher fluxes, resulting in the SS-E3 tube achieving the highest HTCs among all the heat transfer tubes.

(4) Under higher mass flux conditions, both the SS-E2 and SS-E3 tubes demonstrate HTCs that are comparable to or even exceed those of the copper Cu-MF tube, reaching the heat transfer performance that makes them viable alternatives to the Cu-MF tube.

(5) The predictive accuracy of six different HTC correlations was analyzed for the two smooth tubes in this study. One of these correlations was selected and modified to develop a predictive correlation applicable to the four enhanced tubes. The new correlation is able to predict 96.8% of the data points within a ±20% margin of error.

## Acknowledgments

The authors would like to thank the financial support from the National Natural Science Foundations of China (52320105001 and 52076187).

## Nomenclature

| | |
|---|---|
| $Bo$ | boiling number |
| $Co$ | convective number |
| $d$ | diameter, mm |
| $d_h$ | hydraulic diameter, mm |
| $E$ | enhancement |
| $EF$ | enhancement factor |
| $Fr$ | froude number |
| $G$ | mass flux, $kg/(m^2s)$ |
| $g$ | gravitational acceleration, $m/s^2$ |
| $h$ | HTC, $kW/(m^2K)$ |
| $h_{lv}$ | latent heat of vaporization, J/kg |
| $K$ | leading coefficient |
| $k$ | thermal conductivity, W/(m·K) |
| $M$ | molecular weight, g/mol |
| $MAE$ | mean absolute error |
| $MRE$ | mean relative error |
| $m$ | mass flow rate, kg/h |
| $P$ | pressure, Pa |
| $Pr$ | Prandtl number |
| $P_r$ | conversion pressure, $(P/P_{crit})$ |
| $PEF$ | performance evaluation factors |
| $q$ | heat flux, $kW/m^2$ |
| $Re$ | Reynolds number |
| $S$ | suppression |
| $T$ | temperature, K |
| $We$ | Weber number |
| $X_{tt}$ | Martinelli parameter |
| $x$ | vapor quality |
| *Greek letters* | |
| $\Delta P$ | pressure drop, kPa |
| $\sigma$ | surface tension, N/m |
| | |
| $\mu$ | Viscosity, Pa·s |
| $\rho$ | density, $kg/m^3$ |
| *Subscripts* | |
| *cb* | convective boiling |
| *crit* | critical |
| *e* | enhanced |
| *f* | friction |
| *in* | inlet |
| *l* | liquid phase |
| *lo* | total liquid phase |
| *nb* | nuclear boiling |
| *out* | outlet |
| *ref* | refrigerant |
| *s* | smooth |
| *sat* | saturation |
| *v* | vapor phase |